# Automated crystal orientation mapping by analytic azimuthal-harmonic correlation of sparse Bragg peak lists

Shengbo You[1,†], Jonas Metz[1,†], Johannes Boehmer[1,†], Mingjian Wu[1]*, Johannes Will[1], Jan Vollhüter[2], Steffen Neumeier[2], Pei-Chun Liao[3], Julien Bachmann[3], Erdmann Spiecker[1], Philipp M. Pelz[1]*

[1]Institute of Micro- and Nanostructure Research (IMN) and Center for Nanoanalysis and Electron Microscopy (CENEM), Department of Materials Science and Engineering, Friedrich-Alexander-Universität Erlangen-Nürnberg (FAU), Cauerstraße 3, 91058 Erlangen, Germany

[2]Lehrstuhl für Werkstoffwissenschaften (Allgemeine Werkstoffeigenschaften), Department of Materials Science and Engineering, Friedrich-Alexander-Universität Erlangen-Nürnberg (FAU), Martensstraße 5, 91058 Erlangen, Germany

[3]Chemistry of Thin Film Materials, Section Materials Chemistry, Department of Chemistry and Pharmacy, Friedrich-Alexander-Universität Erlangen-Nürnberg (FAU), Cauerstraße 3, 91058 Erlangen, Germany

†These authors contributed equally to this work.

*Corresponding author: Mingjian Wu, Institute of Micro- and Nanostructure Research (IMN) and Center for Nanoanalysis and Electron Microscopy (CENEM), Department of Materials Science and Engineering, Friedrich-Alexander-Universität Erlangen-Nürnberg (FAU), Cauerstraße 3, 91058 Erlangen, Germany. Email: mingjian.wu@fau.de. ORCID: 0000-0003-2113-0245.

Philipp M. Pelz, Institute of Micro- and Nanostructure Research (IMN) and Center for Nanoanalysis and Electron Microscopy (CENEM), Department of Materials Science and Engineering, Friedrich-Alexander-Universität Erlangen-Nürnberg (FAU), Cauerstraße 3, 91058 Erlangen, Germany. Email: philipp.pelz@fau.de. ORCID: 0000-0002-8009-4515.

**Conflict of interest:** The authors declare none.

## Abstract

Automated crystal orientation mapping indexes 4D-STEM diffraction patterns against simulated templates. We present a harmonic matcher that encodes measured Bragg peak lists and kinematic templates as azimuthal Fourier coefficients on the crystal's radial shells, evaluated at continuous peak positions. A square-root Gaussian kernel and two-sided normalization make the correlogram a normalized kernel correlation, and one inverse fast Fourier transform scores all in-plane angles of each zone axis in the Laue-group fundamental domain. Acquisition parameters are selected by maximizing the explained fraction of measured peaks. In simulations of 1–5 overlapping fcc Au grains, the matcher recovers single grains as reliably as py4DSTEM and more overlapping grains, with the fewest spurious orientations. On $WS_2$ and bent $Sb_2Se_3$ films without ground truth, it explains at least as many measured peaks as py4DSTEM on identical peak lists, and its $Sb_2Se_3$ orientations repeat within 1° between two scans at 95% of positions (py4DSTEM: 75%). Matching runs at up to $2.4 \times 10^5$ patterns per second on one GPU. Non-local harmonic averaging explains more held-out peaks in sparse 30 kV data of a Au film, and a map of a deformed NiAl–Cr(Mo) composite resolves rotations about the beam with a neighbor-difference noise of 0.12°.

# 1 Introduction

Automated crystal orientation mapping (ACOM) in the transmission electron microscope (TEM) characterizes the microstructure of crystalline materials at the nanoscale. By recording a nanobeam or precession electron diffraction pattern at every position of a raster-scanned probe and indexing each pattern against a bank of simulated templates, ACOM generates quantitative crystal orientation and phase maps with nanometer spatial resolution (Rauch et al., 2010; Rauch & Véron, 2014). Precessing the incident electron beam integrates diffracted intensities through the Bragg condition, which reduces dynamical scattering effects and makes kinematic templates more reliable for indexing, although dynamical intensity redistribution remains significant in thicker specimens (Vincent & Midgley, 1994; Midgley & Eggeman, 2015). With the widespread adoption of fast pixelated detectors, this measurement is routinely acquired as a four-dimensional scanning transmission electron microscopy (4D-STEM) dataset, comprising a two-dimensional diffraction pattern at every two-dimensional scan position (Ophus, 2019; Jeong et al., 2021). Consequently, orientation mapping has become a standard 4D-STEM analysis modality, with open-source implementations available in software packages such as py4DSTEM (Savitzky et al., 2021; Ophus et al., 2022) and pyxem (Cautaerts et al., 2022).

Existing template matching implementations differ primarily in how they represent the experimental diffraction patterns and simulated templates, a choice that directly determines the computational cost of the orientation search. For example, pyxem transforms the dense measured diffraction pattern into polar coordinates, such that an in-plane rotation of a sparse template about the beam axis reduces to an azimuthal shift (Cautaerts et al., 2022). By contrast, py4DSTEM first detects discrete Bragg disks, assigns them to the radial shells of the crystal lattice, and determines the optimal in-plane angle for each candidate zone axis via an azimuthal Fourier correlation (Ophus et al., 2022). Both approaches can be extended to indexing multiple overlapping crystals within a single diffraction pattern by iteratively subtracting the reflections of the dominant orientation and re-indexing the residual peaks (Valery et al., 2017). The commercial ASTAR system correlates each dense pattern with a precomputed bank of kinematic templates (Rauch et al., 2010; Rauch & Véron, 2014), and dictionary indexing, first developed for electron backscatter diffraction, compares each pattern with a dictionary of dynamically simulated patterns (Chen et al., 2015). Dense correlation uses all recorded intensity but costs one image comparison per template and in-plane angle; peak-list methods, including ours, reduce each pattern to a few coordinates and intensities before matching. Despite these advances, two fundamental challenges remain across all template matching methods. First, the ratio between the best and second-best correlation scores, which is commonly reported as a reliability or confidence metric, only measures competition within a given template library rather than a calibrated probability of correctness, and certain crystal orientations produce diffraction patterns that are intrinsically ambiguous (Morawiec & Bouzy, 2006). Second, agreement between two independent indexing codes does not guarantee accuracy: when multiple grains overlap along the beam direction, two algorithms can each recover a valid crystal orientation while disagreeing with one another (Valery et al., 2017).

Here, we present the ACOM module of the `scatterem` package, which builds upon the shell-and-harmonic formulation of py4DSTEM (Ophus et al., 2022). Our contribution beyond the state of the art is fourfold:

1. **Analytic harmonic encoding.** We evaluate the azimuthal Fourier coefficients of a measured Bragg peak list analytically at the continuous sub-pixel peak positions, using a soft, differentiable radial assignment of each peak to all neighboring crystal shells. This avoids rasterizing a polar grid, while dense diffraction patterns can still be processed through the same correlator via an interpolated ring integral when discrete peak detection is unreliable under low-dose conditions.
2. **Normalized kernel correlation.** We apply a square-root Gaussian kernel to both the measured pattern and the simulated template and normalize each by its two-sided spectral norm. As a result, the azimuthal correl-ogram directly computes a normalized Gaussian kernel correlation between measured peaks and predicted reflections in reciprocal space, eliminating the systematic bias that otherwise favors templates with many closely spaced radial shells.

3. **Operator-derived symmetry handling.** We construct the zone-axis search grid directly on the fundamental domain of the Laue group using its proper rotation operators for any symmetry group and unit-cell setting, while recovering the improper half of the orientation space at negligible cost from a mirrored branch of the same correlogram.
4. **Data-driven parameter selection.** Because the radial kernel width, the excitation-error envelope width, and the intensity compression power depend on the experimental acquisition conditions rather than the crystal structure alone, we optimize these parameters directly from the data by maximizing the fraction of *measured* Bragg peaks explained by the indexed orientations, preceded by an automated reciprocal-space calibration check.

Only the normalization is tested in isolation (Section 2.5: without it, tilted templates outscore the true zone axis of $WS_2$); we do not ablate the other three contributions separately.

We implement the complete reconstruction and matching pipeline on graphics processing units (GPUs) using PyTorch, accelerated by a fused NVIDIA Warp kernel for harmonic accumulation. We benchmark our method against py4DSTEM and pyxem on identical simulated and experimental datasets, and we systematically analyze the physical and algorithmic limitations revealed by these benchmarks. All templates are kinematic. Our ground truth comes from Bloch-wave simulations of 10 nm Au grains, up to five of them along the beam; in thick, strongly scattering specimens (Supplementary Sections S2 and S5), kinematic intensities predict the measured ones poorly, which limits refinement more than the coarse match (Section 4).

## 2 Materials and Methods

### 2.1 Overview of the algorithm

The orientation mapping procedure has three stages (Fig. 1): Stage 1 runs once per crystal phase to build the template bank, and Stages 2 and 3 run for every diffraction pattern in the scan.

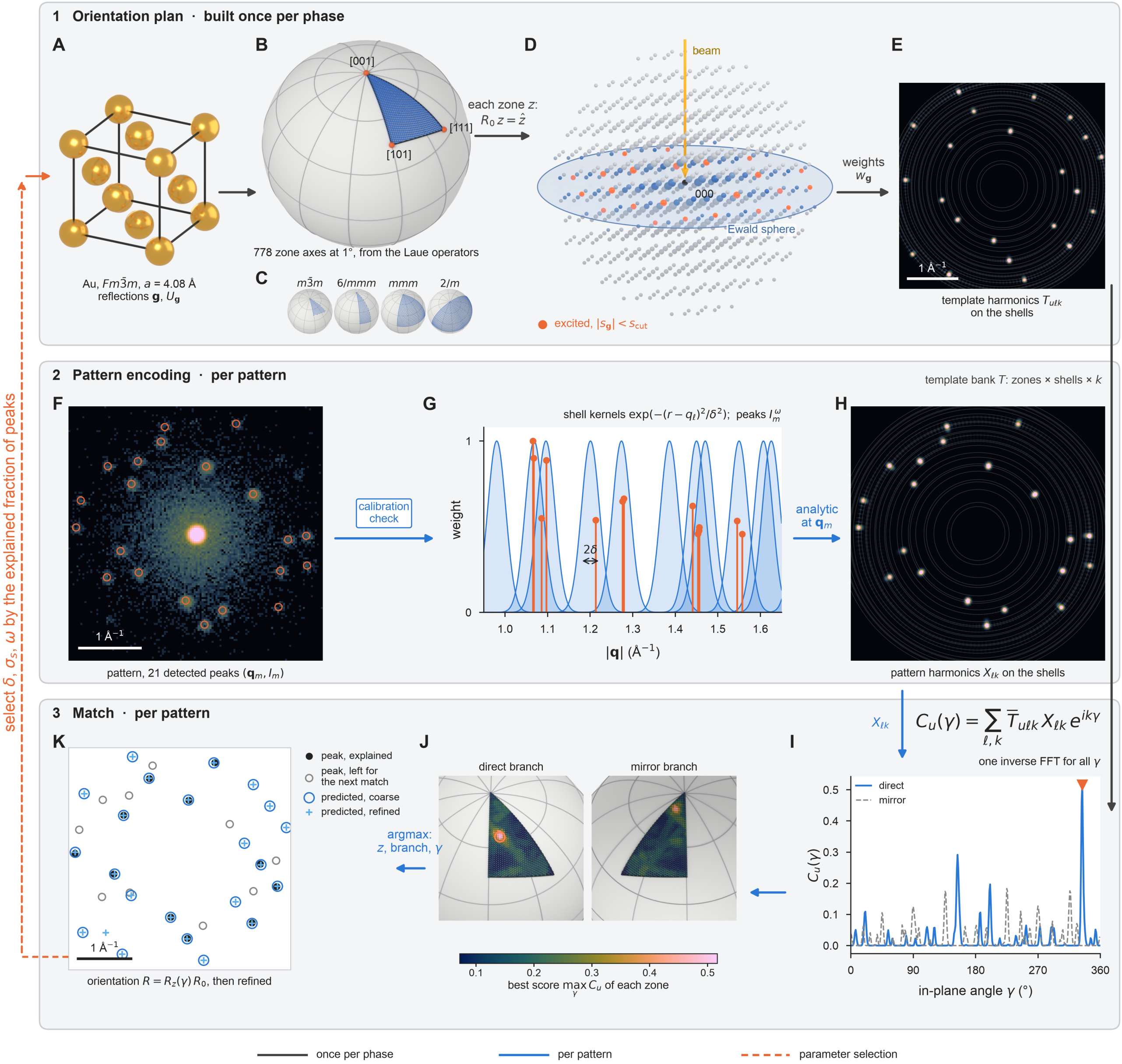

**Fig. 1. Harmonic ACOM in three stages, for one simulated pattern of two overlapping Au grains.** Stage 1 runs once per phase. Stages 2 and 3 run for every pattern; stage 3 reads from right to left. **A**, Unit cell of fcc Au; the phase supplies the reflections $\boldsymbol{g}$ and their Fourier coefficients $U_{\boldsymbol{g}}$. **B**, Zone axes of the plan: the fundamental domain of $m\overline{3}m$ at a 1° step (778 zones), derived from the Laue operators; orange, its corners. **C**, Fundamental domains that the same construction gives for $m\overline{3}m$, $6/mmm$, $mmm$ and $2/m$ (3° step). **D**, Reciprocal lattice of Au with the best-scoring zone rotated onto the beam, and the Ewald sphere at its true radius ($1/\lambda = 39.9$ $Å^{-1}$ at 200 kV, nearly planar at this scale). Orange, the reflections that the plan excites ($|s_{\boldsymbol{g}}| < s_{\mathrm{cut}}$ for a direction of the precession cone); blue to gray, increasing $|s_{\boldsymbol{g}}|$. The sphere radius grows with $|U_{\boldsymbol{g}}|^{1/2}$. **E**, Template harmonics $T_{u\ell k}$ of that zone (Eq. (3)) at the matched in-plane angle, drawn on the shells as $\sum_\ell f_\ell(\varphi) \exp\left(-(r - q_\ell)^2/\delta^2\right)$, where $f_\ell$ is the ring function with the stored coefficients; faint circles, the shells. **F**, Simulated dense pattern (Section 2.10) with its 21 detected peaks (orange). **G**, Soft radial assignment: the square-root kernel of each shell (blue), and the radius and weight $I_m^\omega$ of each peak (orange), between 0.95

and 1.65 $Å^{-1}$. **H**, Pattern harmonics $X_{\ell k}$ (Eq. (5)), drawn as in **E**. **I**, Correlogram $C_u(\gamma)$ (Eq. (6)) of the best zone on the direct and the mirrored branch; triangle, the maximum. **J**, Best score $\max_\gamma C_u$ of every zone on the direct branch and on the mirrored branch, whose zone axes are the antipodes; ring, the best zone. **K**, Reflections predicted by the coarse and the refined orientation, over the measured peaks. Filled, peaks within $\delta$ of a coarse prediction; open gray, peaks that this match does not explain, which stay for the next match. Dashed loop: $\delta$, $\sigma_s$ and $\omega$ are selected by the explained fraction (Section 2.7); here $\delta = 0.03$ $Å^{-1}$, $\sigma_s = 0.04$ $Å^{-1}$ and $\omega = 0.5$. Scale bars, 1 $Å^{-1}$. 3D panels rendered with Blender Cycles from the geometry that `scatterem` computes.

In Stage 1 (Fig. 1 A–E), we build an orientation plan from the reciprocal-lattice vectors $\boldsymbol{g}$ and crystal-potential Fourier coefficients $U_{\boldsymbol{g}}$ of the candidate phase. We sample zone axes quasi-uniformly across the symmetry-reduced fundamental domain of the Laue group; for each zone axis, a baseline rotation $R_0$ aligns it with the beam, the Ewald sphere selects reflections with small excitation error, and the weighted reflections are encoded as azimuthal Fourier coefficients $T_{u\ell k}$ on the discrete radial shells $q_\ell$ of the crystal. No diffraction image is simulated: every template comes from rotating and filtering the phase's single reflection table. The zone-axis grid samples only the two beam-tilt angles, because Stage 3 evaluates all in-plane rotations about the beam simultaneously with an FFT.

In Stage 2 (Fig. 1 F–H), we verify reciprocal-space calibration and encode each pattern's detected Bragg peaks analytically into the same harmonic basis $X_{\ell k}$, softly assigning every peak to neighboring shells without interpolating onto a polar grid.

In Stage 3 (Fig. 1 I–K), a batched contraction over radial shells followed by a one-dimensional inverse FFT yields the azimuthal correlogram $C_u(\gamma)$ across all in-plane angles $\gamma$ simultaneously, while a conjugated evaluation provides a mirrored branch covering the improper half of orientation space. Maximizing over zone axes, branches, and $\gamma$ gives the coarse orientation, which can be refined continuously by gradient ascent. For overlapping grains, unexplained peaks are kept for iterative re-matching. Acquisition-dependent parameters ($\delta$, $\sigma_s$, and $\omega$) are selected by maximizing the fraction of measured peaks explained (dashed loop in Fig. 1). Fig. 2 shows the intermediate numerical arrays for the same simulated pattern.

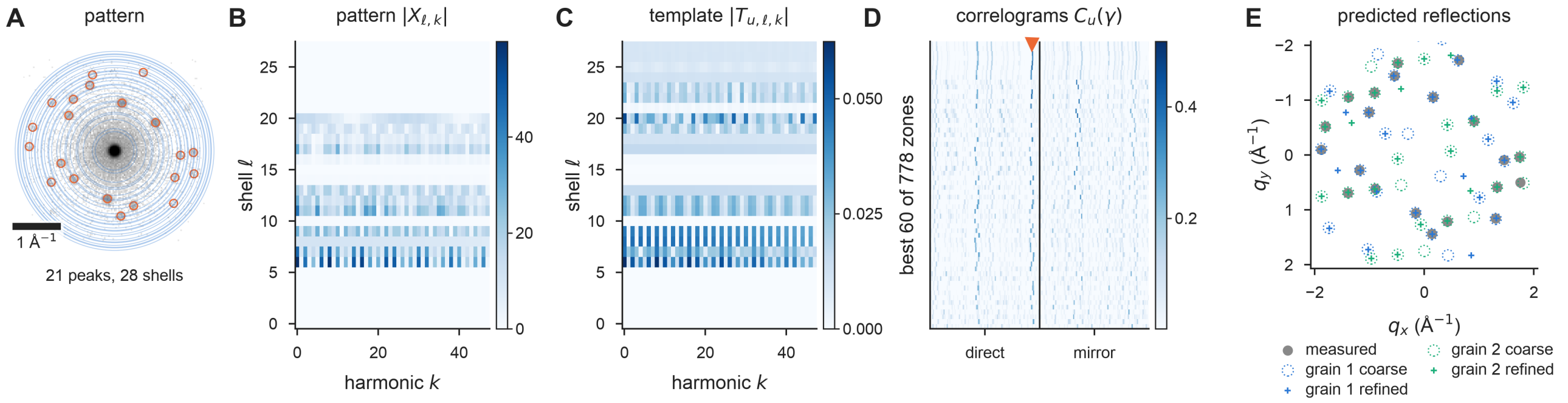

**Fig. 2. Intermediate arrays of the matcher for the pattern of Fig. 1.** **A**, Dense pattern (Bloch-wave forward model, precessed; Section 2.10) with the detected peaks (orange) and the radial shells of the plan (blue). **B**, Magnitudes $|X_{\ell k}|$ of the pattern harmonics, Eq. (5). **C**, Template harmonics $|T_{u\ell k}|$ of the best-scoring zone. **D**, Correlograms $C_u(\gamma)$ of the best-scoring zones on the direct and the mirrored branch, Eq. (6); the triangle marks the argmax. **E**, Reflections predicted by the coarse (dotted rings) and refined (crosses) orientations of the first two matches, over the measured peaks (gray). Scale bar in **A**, 1 $Å^{-1}$. The color bars give the magnitudes in **B** and **C** and the correlation in **D**.

### 2.2 Input and conventions

The primary input to our algorithm is a sparse Bragg peak table containing, for each of the $N$ scan positions, a variable-length list of detected peaks stored in compressed sparse row (CSR) format. Each peak $m$ is specified by its calibrated detector coordinates $\boldsymbol{q}_m = (q_y, q_x)$ in $\text{Å}^{-1}$ in the laboratory frame and its integrated intensity $I_m$. Each candidate crystal phase is defined by a reflection table listing the crystal-frame reciprocal-lattice vectors $\boldsymbol{g}$ and the Fourier coefficients $U_{\boldsymbol{g}}$ of the crystal potential, which we calculate from parameterized relativistic electron scattering factors (Lobato & Van Dyck, 2014). We represent crystal orientations as unit quaternions $(w, x, y, z)$ that rotate vectors from the crystal frame into the laboratory frame, where the $+z$ axis points along the incident electron beam.

For a reflection rotated into the laboratory frame as $\boldsymbol{g}^{\text{lab}} = R\,\boldsymbol{g}$, where $R$ is the $3 \times 3$ rotation matrix corresponding to the crystal orientation, we evaluate the excitation error on the curved Ewald sphere assuming that both the incident beam direction and the specimen foil normal lie along $\hat{\boldsymbol{z}}$ (Hirsch et al., 1965; Williams & Carter, 2009):

$$s_{\boldsymbol{g}} = \frac{2g_z^{\text{lab}} - \lambda\,|\boldsymbol{g}|^2}{2 - 2\lambda g_z^{\text{lab}}}, \tag{1}$$

where $\lambda$ is the relativistic electron wavelength. We note that this sign convention matches the kinematic forward model implemented in `scatterem` for diffraction pattern simulation. When modeling precession electron diffraction, we average the excitation envelope over a discrete ring of 12 incident beam directions $\hat{\boldsymbol{z}}_p$ tilted at the precession semi-angle; without precession, one axial direction is used. Supplementary Table S2 gives the precession semi-angle of each data set.

### 2.3 Orientation plan

For each candidate crystal phase, we construct an orientation plan once prior to matching (Fig. 1 A–E). The plan consists of three components: a symmetry-reduced grid of zone axes, a set of radial diffraction shells, and a bank of precomputed template harmonics.

To generate the zone-axis grid, we close the proper rotation subgroup of the crystal's Laue group numerically from its generators (Grosse-Kunstleve, 1999) and sample the unit sphere quasi-uniformly at the desired angular step. Under Friedel's law (which equates each zone axis to its antipode), we retain one canonical representative per symmetry orbit to form a fundamental sector (Nolze & Hielscher, 2016) and filter boundary-seam duplicates (Supplementary Section S6.1). Unlike reciprocal-space asymmetric units tabulated for reference settings (Grosse-Kunstleve et al., 2002), this operator-based construction requires no predefined wedge and applies to all eleven Laue groups in any unit-cell setting (778 zone axes for $m\overline{3}m$ at $1^\circ$ all counts in Supplementary Table S7). For each retained zone axis $\boldsymbol{u}$, a baseline rotation $R_0$ aligns $R_0\boldsymbol{u} = \hat{\boldsymbol{z}}$ to fix the in-plane azimuthal origin.

Next, we cluster the reciprocal-space radii $|\boldsymbol{g}|$ of all symmetry-allowed reflections into $S$ discrete radial shells with mean radii $q_\ell$ ($\ell = 1, ..., S$) using a radial merging tolerance of 0.01 $\text{Å}^{-1}$.

To compute the template harmonics for each zone axis $\boldsymbol{u}$ (index $u$), we rotate the reciprocal-lattice reflections into the laboratory frame via $R_0$ and weight each reflection $\boldsymbol{g}$ by

$$w_{\boldsymbol{g}} = \left[ |U_{\boldsymbol{g}}|^2 \exp\left( -\frac{s_{\boldsymbol{g}}^2}{2\sigma_s^2} \right) \right]^{\omega} q_{\ell(\boldsymbol{g})}^{\rho}\, \mathbb{1}\left[ |s_{\boldsymbol{g}}| < s_{\text{cut}} \right], \tag{2}$$

where $q_{\ell(\boldsymbol{g})}$ is the radius of the shell containing $\boldsymbol{g}$, $\mathbb{1}[\cdot]$ denotes the indicator function, $\sigma_s$ is an effective excitation-error width that models the reciprocal-lattice rod (relrod) extension due to finite specimen thickness, beam convergence, and local bending, $s_{\text{cut}}$ is an independent excitation-error cutoff (by default $s_{\text{cut}} = \delta$), $\omega$ is an intensity power exponent that compresses the dynamic range of the structure factors, and $\rho$ is a radial weighting exponent that emphasizes higher-angle reflections carrying finer angular resolution (Ophus et al., 2022). Because the same exponent $\omega$ compresses the measured peak intensities (Eq. (5)), it controls how strongly the match weights intensity relative to peak position ($\omega = 1$ gives kinematic intensity weighting; $\omega \to 0$ weights all excited reflections and detected peaks equally). Values below $1/2$ are therefore physically valid, and the search of Section 2.7 selects them where dynamical scattering weakens kinematic intensity agreement. Since the reflection table covers all reciprocal-lattice vectors up to detector radius $q_{\text{max}}$ on the curved Ewald sphere (Eq. (1)), higher-order Laue zone reflections enter any template automatically whenever $|s_{\boldsymbol{g}}| < s_{\text{cut}}$. We then evaluate the azimuthal Fourier coefficients of the template on each shell $\ell$ as

$$T_{u\ell k} = E_{\ell k} \sum_{\boldsymbol{g}} w_{\boldsymbol{g}} \exp\left(-\frac{(|\boldsymbol{g}_\perp| - q_\ell)^2}{\delta^2}\right) e^{-ik\psi_{\boldsymbol{g}}}, \quad E_{\ell k} = \exp\left(-\frac{k^2\delta^2}{4q_\ell^2}\right), \tag{3}$$

where $\delta$ is the reciprocal-space kernel width, $\psi_{\boldsymbol{g}}$ is the azimuthal angle of the in-plane projection $\boldsymbol{g}_\perp$, and $k = 0, ..., K - 1$ with $K = n_\gamma/2 + 1$ for $n_\gamma$ azimuthal angle bins (set to 360 by default). In Eq. (3), each reflection contributes to nearby shells through a radial Gaussian of variance $\delta^2/2$, which corresponds to the square root of a Gaussian kernel of width $\delta$, while $E_{\ell k}$ is the corresponding azimuthal square-root Gaussian envelope of arc length $\delta$ at shell radius $q_\ell$. Each template is subsequently divided by its two-sided spectral norm,

$$\|T_u\|^2 = \sum_{\ell} \left( |T_{u\ell 0}|^2 + 2 \sum_{k>0} |T_{u\ell k}|^2 \right), \tag{4}$$

which equals the $L_2$ norm of the real-valued ring functions represented by the one-sided Fourier spectrum, and stored in complex-conjugated form. For precessed acquisitions, we average the excitation envelope in Eq. (2) over the ring of incident beam directions prior to computing Eq. (3), thereby incorporating reflections excited off the zero-order Laue zone circle.

## 2.4 Pattern harmonics

We encode the detected Bragg peaks of each experimental diffraction pattern analytically into the same shell-and-harmonic basis at their continuous measured coordinates (Fig. 1 F–H; Fig. 2 A, B):

$$X_{b\ell k} = E_{\ell k} \sum_{m \in b} I_m^\omega \exp\left(-\frac{(r_m - q_\ell)^2}{\delta^2}\right) e^{-ik\varphi_m}, \tag{5}$$

where $b = 1, ..., N$ indexes the scan positions, $m \in b$ runs over the detected peaks in pattern $b$, $\ell$ is the radial shell index, $k$ is the harmonic order, $r_m = |\boldsymbol{q}_m|$ is the measured peak radius, and $\varphi_m = \text{atan2}(q_y, q_x)$ is the peak azimuth.

Because each peak contributes to all radial shells within approximately $2\delta$, the assignment of peaks to shells is smooth and differentiable with respect to the peak coordinates. We automatically exclude peaks located within half the radius of the innermost crystal shell, corresponding to the transmitted central beam. In experimental datasets, the central disk is often several orders of magnitude brighter than the Bragg disks and carries an arbitrary azimuthal angle; if retained, it systematically biases the matcher toward zone axes that excite the innermost shell. For fast forward evaluation on CUDA GPUs without automatic differentiation, a fused NVIDIA Warp kernel accumulates Eq. (5) without materializing intermediate peak-harmonic arrays, while native PyTorch provides the differentiable path. For low-dose datasets where discrete Bragg peak detection fails, dense patterns can enter the same correlator via radial-Gaussian-weighted ring sampling along each shell (Supplementary Section S6.1).

## 2.5 Correlation and match

After normalizing the pattern coefficients $X_b$ by the two-sided spectral norm defined in Eq. (4), we compute the azimuthal correlogram for every pattern $b$, zone axis $u$, and in-plane angle $\gamma$ via a single batched contraction over the shells followed by a one-dimensional inverse real FFT over $k$ (Fig. 1 I):

$$C_{bu}(\gamma) = \sum_{\ell} \sum_{k=-K+1}^{K-1} \overline{T}_{u\ell k} X_{b\ell k} e^{ik\gamma}. \tag{6}$$

Here, the negative harmonic orders satisfy $T_{u\ell(-k)} = \overline{T}_{u\ell k}$ and $X_{b\ell(-k)} = \overline{X}_{b\ell k}$ because the underlying ring functions are real-valued. Because both the pattern and the template incorporate the square-root Gaussian kernel and are normalized by their respective $L_2$ norms, $C_{bu}(\gamma)$ approximates, up to the small-angle polar separation in Eq. (3), the normalized two-dimensional Gaussian kernel correlation $\sum_m \sum_{\boldsymbol{g}} I_m^{\omega} w_{\boldsymbol{g}} \exp(-|\boldsymbol{q}_m - R\boldsymbol{g}_{\perp}|^2 / 2\delta^2)$ between the measured Bragg peaks and the rotated template reflections, with values bounded in $[0, 1]$. A predicted reflection without a measured peak adds nothing to the numerator but stays in the template norm, so missing strong reflections lower the score of that zone axis in proportion to their weight $w_{\boldsymbol{g}}$. The correlation has no explicit penalty for them: a pattern goes to the best-scoring zone axis and phase even if strong predicted reflections are absent. Such matches show a low reliability ratio and a low recall (Section 2.9), and the point-process likelihood of Section 2.6 charges each absent but detectable reflection explicitly. Two-sided normalization is essential for phases with many closely spaced radial shells: for 2H-$WS_2$ ($c = 12.5$ Å, 43 shells, median spacing 0.028 $Å^{-1}$), an unnormalized correlation lets templates tilted roughly $70^\circ$ from the true $[0001]$ axis populate adjacent shells and outscore the sparser true zone axis.

Evaluating the same contraction with the conjugated pattern coefficients $\overline{X}_{b\ell k}$ yields a mirrored correlogram $C_{bu}^{\mathrm{m}}(\gamma)$, which scores the diffraction pattern reflected across the $y$ axis. We determine the optimal zone axis, branch, and in-plane angle by finding the global maximum over $u$, the direct and mirrored branches, and $\gamma$, followed by a three-point parabolic interpolation to refine $\gamma$ to sub-bin precision. On the direct branch, the resulting crystal orientation is given by $R = R_z(\gamma)R_0$, where $R_z(\gamma)$ denotes an in-plane rotation by $\gamma$ about the beam axis. On the mirrored branch, the orientation is given by $R = D\,R_z(\gamma)R_0$ with the proper rotation matrix $D = \mathrm{diag}(-1, 1, -1)$, which preserves the Laue-circle excitation asymmetry matched by the mirrored template. Because the zone-axis grid only needs to sample the proper rotation subgroup of the Laue group, this mirrored branch recovers the improper half of the orientation space without increasing the size of the template bank. The zone-axis contraction can be streamed in chunks to bound GPU memory, and a deterministic near-tie rule (breaking ties within numerical precision by lowest index) keeps the indexed orientations identical across hardware and chunk sizes (Supplementary Section S6.1).

For each indexed orientation, we compute a reliability metric defined as $1 - C_2/C_1$, where $C_1$ is the highest correlation score and $C_2$ is the highest score among zone axes more than $5^\circ$ from the winning zone axis. As discussed in Section 4, this ratio measures match uniqueness within the template library rather than a calibrated probability (Morawiec & Bouzy, 2006).

For multi-phase samples, each pattern is assigned to the phase with the highest correlation score (and optional non-negative least-squares phase-fraction estimation is described in Supplementary Section S6.1). To index $n > 1$ overlapping crystals per pattern, we attenuate measured peaks within $\delta/2$ of the current match's predicted reflections (ramping linearly to $\delta$) and re-match the residual peak list iteratively (Valery et al., 2017), reporting the first-pass reliability ratio so confidence values stay comparable across multi-grain settings.

## 2.6 Refinement

Because the coarse template match is discretized by the angular step of the zone-axis grid and the azimuthal FFT bin size, we refine the coarse orientation by performing gradient ascent on the continuous kernel correlation between the measured peaks and the reflections of a continuously parameterized rotation $R$:

$$\mathcal{K}(R) = \frac{\sum_m \sum_{\boldsymbol{g}} I_m^{\omega} \, w_{\boldsymbol{g}}(R) \, \kappa_{m\boldsymbol{g}}(R)}{\left(\sum_{\boldsymbol{g}} w_{\boldsymbol{g}}(R)^2\right)^{1/2}}, \tag{7}$$

where the spatial Gaussian peak kernel is defined as

$$\kappa_{m\boldsymbol{g}}(R) = \exp\left(-|\boldsymbol{q}_m - (R\boldsymbol{g})_\perp|^2 \, / 2\delta^2\right), \tag{8}$$

and the reflection weight is $w_{\boldsymbol{g}}(R) = |U_{\boldsymbol{g}}|^{2\omega} \, \bar{e}_{\boldsymbol{g}}(R)^{\omega} \, \chi_{\boldsymbol{g}}(R)$. Here $\bar{e}_{\boldsymbol{g}}$ is the Gaussian excitation envelope of width $\sigma_s$ (averaged over the precession ring for precessed data), and $\chi_{\boldsymbol{g}}(R) = \text{sigmoid}\left(\left(s_{\text{cut}} - |s_{\boldsymbol{g}}(R)|\right)/w_\chi\right)$ is a smooth excitation gate limiting the score to reflections inside the coarse template cutoff (Eq. (2)). Without this gate, $\omega < 1$ lifts the tails of the envelope and rewards tilting unmeasurable reflections out of the Bragg condition (Section 4). Each orientation is parameterized as a tangent rotation vector about its coarse match, $R = \exp([\boldsymbol{w}]_\times) R_{\text{seed}}$, and refined in batches with Adam (Kingma & Ba, 2015) using cosine learning-rate decay (optimization schedule and numerical details in Supplementary Section S6.2). As shown in Supplementary Section S5, gradient refinement must use the same kernel width $\delta$ as the coarse match.

Because the orientation-dependent normalization denominator in Eq. (7) causes systematic drift during gradient refinement (Section 4), we also formulated a joint refinement algorithm that optimizes all $n$ candidate orientations of a pattern simultaneously under a statistical point-process likelihood. We model the detected peaks $(\boldsymbol{q}_m, y_m)$ as a marked Poisson point process (Kingman, 1993; Daley & Vere-Jones, 2003) in which each reflection $\boldsymbol{g}$ of grain $j$ generates at most one detected peak with detection probability $d_{j\boldsymbol{g}}$, Gaussian detector position $\mathcal{N}\left(\left(R_j \boldsymbol{g}\right)_\perp, \sigma_q^2 \boldsymbol{I}\right)$, and heavy-tailed Student-$t$ ($\nu = 4$, scale $\sigma_I$) logarithmic intensity centered at $\log I_{j\boldsymbol{g}}$, where $I_{j\boldsymbol{g}} = a_j \, |U_{\boldsymbol{g}}|^2 \, \bar{e}_{j\boldsymbol{g}}$ with per-grain scale $a_j$ and precession-averaged excitation envelope $\bar{e}_{j\boldsymbol{g}}$ of width $\sigma_{s,j}$. Unexplained peaks follow a uniform background Poisson process of density $\beta$. The single-pattern log-likelihood is

$$\log \mathcal{L} = \sum_m \log \left[ \beta + \sum_{j,\boldsymbol{g}} d_{j\boldsymbol{g}} \, p_{j\boldsymbol{g}}(\boldsymbol{q}_m, y_m) \right] - \sum_{j,\boldsymbol{g}} d_{j\boldsymbol{g}} - \beta A, \tag{9}$$

where $p_{j\boldsymbol{g}}$ is the joint position and log-intensity density and $A$ is the active detector area multiplied by the observed range of $\log y$. The first term softly partitions responsibility for each measured peak across all candidate grains and the background, preventing overlapping grains from sharing credit for the same peak. The second term subtracts the expected count of detected peaks, penalizing an absent strong reflection by at most one nat while barely penalizing reflections below the detection threshold. Because Eq. (9) has no orientation-dependent normalization denominator, the optimizer cannot raise the objective by tilting a crystal to predict fewer reflections. The detection probability uses the same Student-$t$ law, $d_{j\boldsymbol{g}} = 1 - F_\nu\left(\left(\log y_{\min} - \log I_{j\boldsymbol{g}}\right)/\sigma_I\right)$, bounding the influence of dynamically redistributed intensities.

Global hyperparameters ($y_{\min}$, $\sigma_I$, and a scan-level excitation width) are fitted once per dataset on 512 coarse-matched patterns, with $\sigma_q$ set from the measured radial peak scatter. Per-pattern optimization then refines the grain orientations, $a_j$, $\sigma_{s,j}$, and $\beta$ via a warmup stage followed by annealed Adam updates, retaining the iterate with highest log-likelihood so refinement never degrades the objective relative to the coarse match (bounds and schedules in Supplementary Section S6.2).

## 2.7 Parameters from the measurement

The kernel width $\delta$ sets the reciprocal-space distance over which a measured peak correlates with a template reflection. Across our benchmarks, its optimal value cannot be predicted from crystal geometry or peak scatter alone, and setting $\delta$ to half the smallest shell gap can fall below the experimental peak scatter whenever shells are nearly degenerate (Supplementary Section S6.3).

To select $(\delta, \sigma_s, \omega)$ without manual tuning, we run a three-dimensional grid search (since the three parameters are strongly coupled; Supplementary Section S5). At each grid point, we build the orientation plan, index a representative subset of patterns with four candidate orientations per pattern, and evaluate the *explained fraction*: the share of measured Bragg peaks lying within a fixed distance tolerance $\tau$ of any reflection predicted by those four orientations at $|s_{\boldsymbol{g}}| < 0.05\ \text{Å}^{-1}$. The tolerance $\tau$ is fixed across all grid points from the normalized median absolute deviation (NMAD) of measured peak radii around their nearest crystal shell (Supplementary Section S6.3), so the metric does not trivially favor wider kernels $\delta$.

The explained fraction also serves as our comparison yardstick on experimental data. To keep comparisons fair, py4DSTEM is run with the same parameters selected by `scatterem`'s search, and on the Au film we score orientations on held-out peaks (Section 3.5). On the $WS_2$ and $Sb_2Se_3$ data, a higher explained fraction therefore shows a better fit to the measured peaks, not a verified improvement in orientation accuracy. We intentionally use the explained fraction rather than predicted-reflection *recall* (the fraction of predicted reflections supported by a measured peak), because recall depends monotonically on the arbitrary excitation-error cutoff.

## 2.8 Calibration check

An inaccurate reciprocal-space pixel size calibration causes systematic indexing failures that can easily be mistaken for algorithmic deficiencies in the template matcher. To catch calibration errors before indexing, we implement an automated calibration check that identifies the radial shell with the highest total scattering power, computes the median measured peak radius within a window around that shell, and compares it against the theoretical lattice spacing. The routine reports the relative calibration error, the robust radial width of the measured ring, and the minimum calibration error that can be statistically resolved given that ring width. If the resolvable error exceeds the target calibration tolerance due to broad diffraction rings, the check is explicitly flagged as inconclusive rather than passed. We execute this check immediately after Bragg peak detection to halt the pipeline early when the reciprocal-space calibration is invalid.

## 2.9 Evaluation metrics

In experimental datasets lacking ground-truth orientations, neither a high internal correlation score nor agreement with a second indexing package guarantees that an orientation map is accurate. We therefore provide a suite of diagnostic metrics in `scatterem` that separate internal confidence from physical consistency: directional peak support (reporting both measured-peak explained fraction and predicted-reflection recall, with explicit not-a-number handling for empty peak or reflection sets), the data-driven explained fraction described in Section 2.7, and a phase-aware, permutation-invariant comparison between sets of multiple orientations per pattern based on maximum-cardinality bipartite matching, which tallies matched, missed, and spurious grain orientations. All pairwise misorientation angles are symmetry-reduced over the proper rotation operators of the Laue group. Furthermore, when comparing orientation outputs across external software packages that may use different coordinate or passive/active rotation conventions, we determine the frame transformation via an objective physical test (selecting the candidate transformation whose rotated template reflections best explain the measured Bragg peaks, benchmarked against uniformly random rotations) rather than relying on assumed convention mappings.

## 2.10 Ground-truth simulations

To benchmark orientation accuracy against known ground truth rather than inter-code agreement, we simulated 4D-STEM diffraction datasets for polycrystalline columns containing $L = 1$ to $5$ overlapping grains along the beam direction. We constructed a face-centered cubic (fcc) Au phantom (Supplementary Table S2). Each of the $L$ depth layers is generated as an independent two-dimensional Voronoi tessellation of grains with uniformly sampled random orientations, such that each probe position illuminates $L$ crystallographically unrelated grains. We simulated two thickness regimes: a constant-layer-thickness regime in which each layer is 10 nm thick (giving a total specimen thickness of $10L$ nm), and a fixed-total-thickness regime in which a 30 nm foil is subdivided into $L$ layers of equal thickness. For each configuration, we generated independent realizations using 3 random seeds.

Because an axial electron beam passing through a randomly oriented 10 nm grain excites too few Bragg reflections for unambiguous indexing, we modeled the acquisition as precession-assisted nanobeam electron diffraction (Table S2). We compared two forward scattering models: the native kinematic forward model of `scatterem` averaged over the precession ring, and a dynamical Bloch-wave model that solves the eigenvalue problem independently within each grain layer for each precession tilt and sums the resulting intensities incoherently across layers. This Bloch-wave model captures dynamical intensity redistribution within each individual grain while neglecting coherent multiple scattering from one grain layer into the next. The simulated reflections are rendered into dense diffraction patterns complete with a bright central transmitted disk, a radially decaying diffuse background, and shot noise (pattern size, sampling and dose in Table S2).

To ensure a fair comparison, all peak-based codes receive the exact same Bragg peak table, extracted once from the simulated dense patterns by radial-median background subtraction and matched-filter peak detection (detection settings, precision, and recall in Supplementary Section S6.3 and Table S3), while pyxem receives the centered dense patterns. In `scatterem`, we select $(\delta, \sigma_s, \omega)$ automatically (Section 2.7), extract five candidate orientations per pattern on a $1^\circ$ orientation plan (Supplementary Table S4), and refine them both jointly with Eq. (9) and independently with Eq. (7). We run py4DSTEM on the identical peak lists both with `scatterem`'s selected parameters on a $1^\circ$ grid and with its native defaults on its $2^\circ$ grid, and pyxem on a $1^\circ$ grid, extracting five matches per pattern in every case (software versions and frame-convention verification in Supplementary Section S6.3).

We evaluate multi-grain indexing accuracy at each scan position by matching the predicted orientation set against the ground-truth grain orientations via maximum-cardinality bipartite assignment (Section 2.9) after cubic ($m\overline{3}m$) symmetry reduction, excluding positions adjacent to Voronoi grain boundaries. We report the *recovered fraction* (percentage of true grains matched within $2^\circ$ or $5^\circ$ by the top $n$ predictions, with $n = L$ giving each code as many guesses as overlapping layers) and the *spurious rate* (percentage of predictions matching no true grain). All benchmark values reported here and in Section 3.2 are generated directly from the saved result files during compilation.

### 2.11 Implementation

We implemented the harmonic ACOM module in PyTorch (Paszke et al., 2019) for multi-core CPUs and CUDA GPUs, with an optional fused NVIDIA Warp kernel for harmonic accumulation and configurable chunking to bound GPU memory. All stages run through `scatterem`'s modular runner with automatic provenance tracking and direct export to voxelized lattice fields for crystallographic tomography (Supplementary Section S6.1).

Constructing the orientation plan takes 0.1 to 4.5 s per crystal phase and hyperparameter set. Once the plan is built, per-scan runtime is governed by the matching stage (harmonic encoding, shell contraction, inverse FFT, and argmax reduction). On one NVIDIA H200 GPU across 65,536 synthetic fcc Au patterns (one match per pattern; Supplementary Tables S3 and S4), matching runs at $2.4 \times 10^5$ patterns/s on a $2°$ plan (203 zone axes) and $6.7 \times 10^4$ patterns/s on a $1°$ plan (778 zone axes), with virtually identical speeds for fcc Cu (11 shells). Runtime scales nearly linearly with the number of zone axes and extracted orientations per pattern. These rates cover matching only: shared Bragg peak detection takes minutes on a full scan (Supplementary Table S5), and direct CPU/GPU comparisons with py4DSTEM are reported on the CuTd frame (Supplementary Table S6). Experimental throughputs in Section 3 (from about $2 \times 10^2$ to $10^5$ patterns/s) are lower because those analyses use more shells, finer or lower-symmetry plans, multiple matches per pattern, workstation GPUs, or include plan construction (Supplementary Section S6.3).

## 3 Results

### 3.1 Data sets and protocol

We evaluate our algorithm and compare its performance against existing packages across two experimental 4D-STEM datasets spanning distinct crystallographic regimes: (1) the polycrystalline 2H-$WS_2$ thin-film dataset from the py4DSTEM tutorials, which exhibits a strong $[0001]$ out-of-plane fiber texture; and (2) a bent, orthorhombic $Sb_2Se_3$ thin film with a large unit cell, scanned twice over the same area so that the repeatability of each code can be measured without ground truth. As additional tests, the Supplementary Material compares the codes on a multiply twinned Cu nanotetrahedron (CuTd, Section S2) and on the multi-grain AuAgPd alloy nanowire dataset originally used to benchmark py4DSTEM ACOM (Ophus et al., 2022), in which multiple grains overlap along the wire thickness (Section S5). In addition, we demonstrate our method on a further experimental dataset acquired from a polycrystalline Au thin film in a scanning electron microscope (SEM) equipped with a sparse event-driven Timepix3 detector (Section 3.5), and we map local lattice rotations in a deformed NiAl–Cr(Mo) composite over a $1024 \times 1024$ scan (Section 3.6). Supplementary Table S2 lists the specimen and acquisition of every data set, and Supplementary Tables S3 and S4 list its calibration, peak detection and matching parameters. A simulated low-angle grain boundary resolution study and the CuTd comparison are presented in the Supplementary Material (Section 3.7). In all comparisons with py4DSTEM, both algorithms process the *exact same* calibrated Bragg peak list so that any differences reflect only the orientation matching and refinement stages. For pyxem, we supply centered dense diffraction patterns preprocessed according to its recommended workflow (difference-of-Gaussians background subtraction, intensity power 0.5, 360 azimuthal bins, kinematic diffsims templates without the direct beam, $|s_{\boldsymbol{g}}| < 0.05$ $Å^{-1}$, $1°$ orientation grid); we did not tune these settings.

### 3.2 Ground truth: overlapping grains

The results of the multi-grain simulation benchmark described in Section 2.10 are summarized in Fig. 3 and Table 1. Unless noted otherwise, the values discussed below refer to the dynamical Bloch-wave simulations with a layer thickness of 10 nm, evaluated for $n = L$ predictions per pattern at a $2°$ misorientation threshold. The benchmark covers one phase (fcc Au), our own forward models and one peak detector, whose peak list every peak-based code receives; py4DSTEM runs both with `scatterem`'s parameters on the same 1° grid and with its own defaults on its 2° grid. Two limits of the matcher, analyzed in Section 4, also appear in these data: the coarse match picks the wrong one of two Friedel-related branches for 6.3% of the Bloch-wave patterns, and single-orientation refinement with Eq. (7) drifts from the true orientation by a median of 0.8° near zone axes.

**Table 1.** Recovered fraction of true grains (top line) and spurious rate (bottom line), in percent, mean ± standard deviation over seeds, for $n = L$ predictions within 2°, 10 nm per layer, positions at grain boundaries excluded. *`scatterem`* refines the five matches of a pattern jointly with Eq. (9); *`scatterem` (coarse)* is the same run before refinement. Bold: the highest recovered fraction and the lowest spurious rate of each row.

| Forward | $L$ | `scatterem` | `scatterem` (coarse) | py4DSTEM | py4DSTEM (matched) | pyxem |
| --- | --- | ---: | ---: | ---: | ---: | ---: |
| Bloch | 1 | 97.6 ± 3.0<br>2.4 ± 3.0 | **98.3 ± 2.8**<br>**1.7 ± 2.8** | 96.2 ± 6.6<br>3.8 ± 6.6 | 85.0 ± 12.8<br>15.0 ± 12.8 | 53.7 ± 14.3<br>46.3 ± 14.3 |
| | 2 | **88.7 ± 3.7**<br>**11.3 ± 3.7** | 88.1 ± 7.8<br>11.9 ± 7.8 | 85.6 ± 10.7<br>14.4 ± 10.7 | 77.8 ± 16.6<br>22.2 ± 16.6 | 15.7 ± 2.8<br>84.3 ± 2.8 |
| | 3 | **81.4 ± 3.7**<br>**18.6 ± 3.7** | 72.9 ± 5.5<br>27.1 ± 5.5 | 68.2 ± 3.9<br>31.8 ± 3.9 | 67.0 ± 15.7<br>33.0 ± 15.7 | 10.3 ± 0.8<br>89.7 ± 0.8 |
| | 4 | 62.9 ± 8.4<br>37.1 ± 8.4 | **66.4 ± 5.7**<br>**33.6 ± 5.7** | 49.8 ± 6.0<br>50.2 ± 6.0 | 49.7 ± 10.8<br>50.3 ± 10.8 | 5.4 ± 2.9<br>94.6 ± 2.9 |
| | 5 | 50.3 ± 2.0<br>49.7 ± 2.0 | **52.3 ± 1.1**<br>**47.7 ± 1.1** | 28.0 ± 4.8<br>72.0 ± 4.8 | 25.5 ± 4.0<br>74.5 ± 4.0 | 5.8 ± 0.7<br>94.2 ± 0.7 |
| kinematic | 1 | 97.4 ± 2.3<br>2.6 ± 2.3 | **98.4 ± 2.5**<br>**1.6 ± 2.5** | **98.4 ± 2.7**<br>**1.6 ± 2.7** | 76.7 ± 16.7<br>23.3 ± 16.7 | 53.2 ± 13.1<br>46.8 ± 13.1 |
| | 2 | **84.2 ± 5.8**<br>**15.8 ± 5.8** | 81.7 ± 3.3<br>18.3 ± 3.3 | 77.2 ± 16.3<br>22.8 ± 16.3 | 69.6 ± 21.5<br>30.4 ± 21.5 | 16.4 ± 3.0<br>83.6 ± 3.0 |
| | 3 | **68.6 ± 3.7**<br>**31.4 ± 3.7** | 62.5 ± 7.4<br>37.5 ± 7.4 | 45.1 ± 7.6<br>54.9 ± 7.6 | 40.4 ± 4.3<br>59.6 ± 4.3 | 6.8 ± 3.0<br>93.2 ± 3.0 |
| | 4 | **50.6 ± 7.9**<br>**49.4 ± 7.9** | 46.3 ± 11.3<br>53.7 ± 11.3 | 31.7 ± 11.3<br>68.3 ± 11.3 | 40.0 ± 16.1<br>60.0 ± 16.1 | 4.3 ± 0.9<br>95.7 ± 0.9 |
| | 5 | **25.8 ± 4.2**<br>**74.2 ± 4.2** | 24.2 ± 6.5<br>75.8 ± 6.5 | 12.7 ± 4.9<br>87.3 ± 4.9 | 17.4 ± 4.3<br>82.6 ± 4.3 | 3.3 ± 1.1<br>96.7 ± 1.1 |

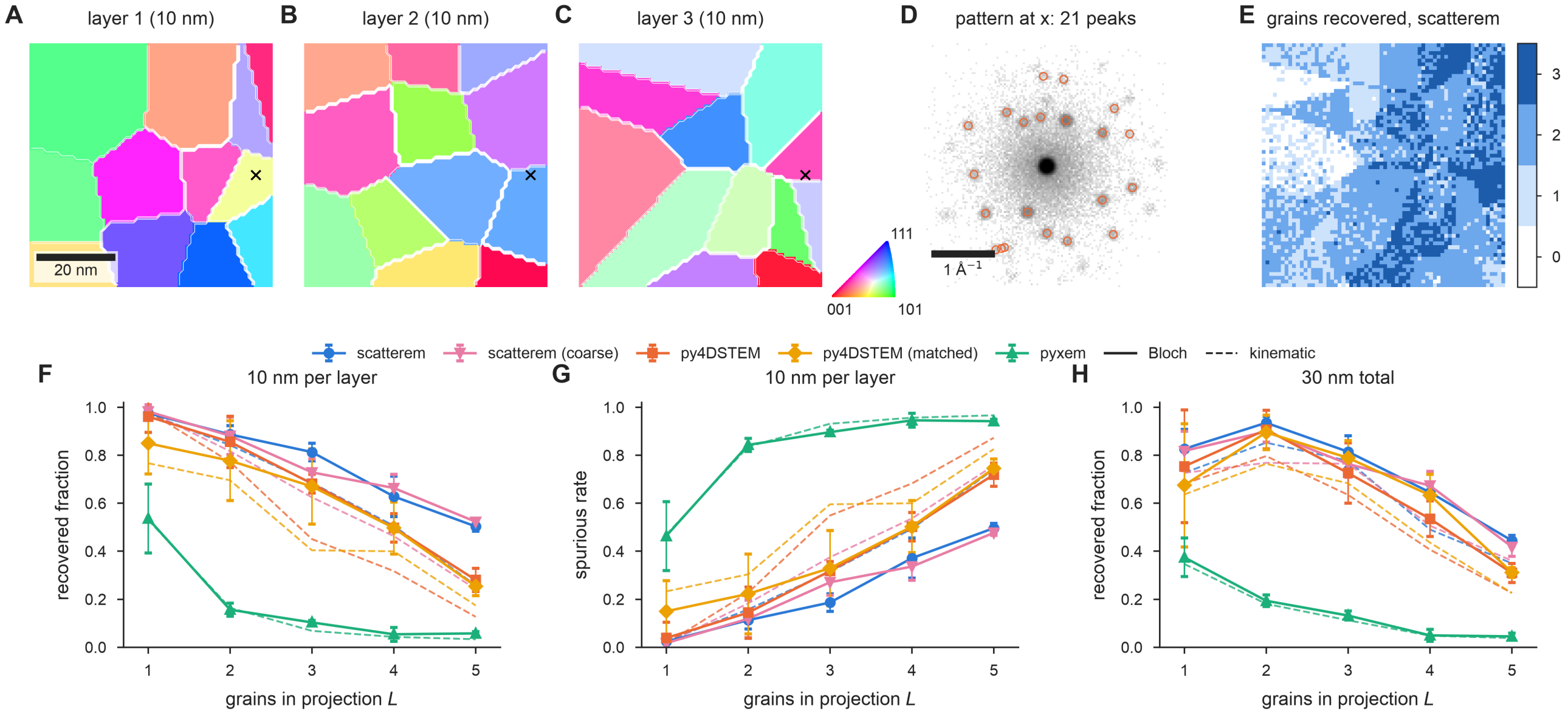

**Fig. 3. Orientation recovery against ground truth as grains overlap in projection.** **A–C**, True grain maps of the three layers of one $L = 3$ phantom in inverse-pole-figure colors along the beam (key right of **C**); the cross marks the probe position of **D**. **D**, Dense pattern at that position with the detected peaks. **E**, Number of true grains that `scatterem` recovers per probe position (any of its five jointly refined matches within 2°). **F**, Recovered fraction and **G**, spurious rate versus $L$ for each code ($n = L$ predictions, 2°, 10 nm per layer; Bloch-wave forward model solid, kinematic dashed; mean ± standard deviation over seeds; positions at grain boundaries excluded). **H**, Recovered fraction versus $L$ in a 30 nm foil split into $L$ layers, which separates overlap from total thickness. Scale bars, 20 nm in **A** (also for **B**, **C** and **E**), and 1 Å$^{-1}$ in **D**.

For a single crystal layer ($L = 1$), `scatterem`'s coarse matcher and py4DSTEM with its native defaults recover true orientations reliably, reaching 98.3 ± 2.8% and 96.2 ± 6.6%, respectively, and near-perfect recovery on the kinematic patterns (Table 1). Running py4DSTEM on a 1° grid with `scatterem`'s selected parameters recovers fewer single grains, while pyxem on dense patterns recovers about half within 2° (Table 1; 5° value in Supplementary Table S5).

Recovery decreases across all methods as overlapping layers increase (Fig. 3 F; Table 1). For $L \geq 2$, `scatterem`'s coarse match recovers more grains with fewer spurious predictions than py4DSTEM or pyxem (Fig. 3 G; Table 1), reaching 52.3 ± 1.1% at $L = 5$ versus 28.0 ± 4.8% for py4DSTEM. Scoring all five candidates instead of the top $L$ barely changes recovery (Supplementary Table S5), showing that missed grains are absent from the top five rather than misranked.

This drop with $L$ is governed by the number of detectable Bragg peaks per grain rather than the angular search. Because total dose is shared across layers and disks overlap, the median detected peak count rises only from 10 at $L = 1$ to 22 at $L = 5$ (Supplementary Table S3), leaving too few peaks per grain for unambiguous indexing. Subdividing a fixed 30 nm foil into $L$ layers decouples overlap from thickness (Fig. 3 H): a single 30 nm grain produces only 8 median peaks under 1° precession because its shorter relrods intersect the Ewald sphere at fewer reflections, recovering fewer grains than two 15 nm layers at $L = 2$ (Supplementary Table S5). Kinematic simulations show the same trend with slightly lower multi-grain recovery because fewer peaks clear the noise floor (Table 1; Supplementary Table S5).

Refining the five candidates independently with Eq. (7) preserves single-grain recovery and lowers median error, but for $L \geq 2$ orientations increasingly drift outside $2^\circ$ (reducing $L = 3$ recovery to $55.7 \pm 3.2\%$ Supplementary Table S5) due to cross-talk from overlapping grains amplified by the normalization denominator (Section 4). Jointly refining all five candidates with the marked Poisson point-process likelihood (Eq. (9)) avoids most of this loss and halves the $L = 1$ median error to $0.22^\circ$, keeping median error below the coarse match through $L = 5$ (Supplementary Table S5). Joint refinement stays within two percentage points of the coarse recovery at $L = 1, 2$ and surpasses it at $L = 3$ (Bloch-wave) and $L = 3$–$5$ (kinematic), while falling slightly below coarse recovery at $L = 4, 5$ on the Bloch-wave data (Table 1; Fig. 3 H; analyzed in Section 4). Joint refinement takes 20 to 53 s per simulated scan on one NVIDIA H200 GPU.

### 3.3 $WS_2$: in-plane orientations of a fiber texture

On the polycrystalline 2H-$WS_2$ dataset, we compare a full $6/mmm$ orientation plan at $2^\circ$ step in `scatterem` against py4DSTEM's fiber-texture plan restricted to the $[0001]$ zone axis. Across confident positions on a stride-4 subsample, both packages agree on the in-plane rotation angle within $2^\circ$ at 93.3% of positions (Supplementary Table S5). Because a $[0001]$ pattern of 2H-$WS_2$ has $6mm$ symmetry, the azimuthal correlation has two degenerate maxima; py4DSTEM selects the mirrored branch at roughly half of scan positions (resolved per pattern in our comparison), whereas `scatterem`'s deterministic tie-breaking chooses one consistent branch (synthetic $[0001]$ verification in Supplementary Section S7.1).

Out-of-plane mistilt from $[0001]$ differs between codes and settings: py4DSTEM assigns a nearly uniform $15.8^\circ$ mistilt, while `scatterem` gives a median tilt of $3.0^\circ$ at the default excitation-error width and $13.8^\circ$ with broader thin-flake envelopes under the gated objective of Eq. (7) (comparison with an ungated objective in Supplementary Section S7.1 and Table S5). Fitting ellipses to the six inner $\{100\}$ Bragg peaks provides an independent geometric upper bound on local mistilt via $\cos t$ foreshortening, yielding a median of $10.1^\circ$ with grain-to-grain variation in tilt azimuth. This bound lies between the $3.0^\circ$ and $15.8^\circ$ estimates without deciding between them, showing that kinematic peak positions constrain out-of-plane tilt in a few-layer 2D material only weakly. Under Eq. (7) evaluated at each tested $\sigma_s$, `scatterem`'s orientations score equal to or higher than py4DSTEM's at 96.1–99.7% of positions. On the full dataset (Supplementary Tables S3 and S4), coarse matching on an NVIDIA H200 GPU completes in 0.16 s once the plan is built (102,000 patterns/s) and single-orientation refinement via Eq. (7) adds 0.15 s, whereas shared Bragg disk detection takes several minutes and joint refinement via Eq. (9) is much slower (Supplementary Table S5).

### 3.4 $Sb_2Se_3$: a bent film with a low-symmetry crystal structure

The $Sb_2Se_3$ film tests a large orthorhombic unit cell (space group $Pnma$, ICSD 30973, $a = 11.79$, $b = 3.99$, $c = 11.65$ Å, Laue group $mmm$) with continuously bent grains several micrometers wide. The samples were deposited in an Arradiance GEMSTAR-XT-DR atomic layer deposition (ALD) reactor onto Si/$SiO_x$ TEM grids with $SiO_x$ windows, following a modified protocol established previously (Liao et al., 2026). The films were deposited amorphous and crystallized by annealing in the TEM. A sample deposited with 1500 ALD cycles (about 95 nm thick) and subsequently annealed at about 250 °C in the TEM was used for ACOM analysis here. The film was recorded on a ThermoFisher Spectra TEM at 200 kV using a DECTRIS ARINA detector behind a CEOS CEFID energy filter and a NanoMegas precession system operated at 20 kHz and $0.7^\circ$ precession angle (experimental details of this 20 kHz precession setup will be reported separately). We acquired two $320 \times 320$ scans at 15 nm step over the same area, with and without a 20 eV zero-loss energy filter. Because imperfect descan alignment at 20 kHz precession distorts the beam near the scan edges, we compare codes on the central 3 μm subregion (Fig. 4; 10,000 grid positions). The second scan serves as a repeat measurement of precision only:

any deterministic error shared by both scans passes this test. Peaks are detected per pattern with the matched filter of Section 2.10 using a Poisson noise control, yielding a median of 47 peaks per pattern.

Two adjustments are required for this low-symmetry phase (full calibration and shell-clustering comparisons in Supplementary Section S7.2). First, because the few large grains produce no clean powder rings, we fitted a $2 \times 2$ affine calibration iteratively from indexed patterns, obtaining $\Delta k = 0.016982$ $Å^{-1}$/pixel and 0.66% ellipticity with 0.003% bootstrap uncertainty, which resolves the 1.2% difference between $a$ and $c$. Second, because over a thousand distinct reflection radii below 1.6 $Å^{-1}$ lie closer than the default 0.01 $Å^{-1}$ merging tolerance, single-linkage clustering chains them into wide shells and collapses the explained peak fraction; replacing clustered shells with a uniform 0.01 $Å^{-1}$ radial grid (131 shells) and an explicit scoring tolerance restores matching accuracy.

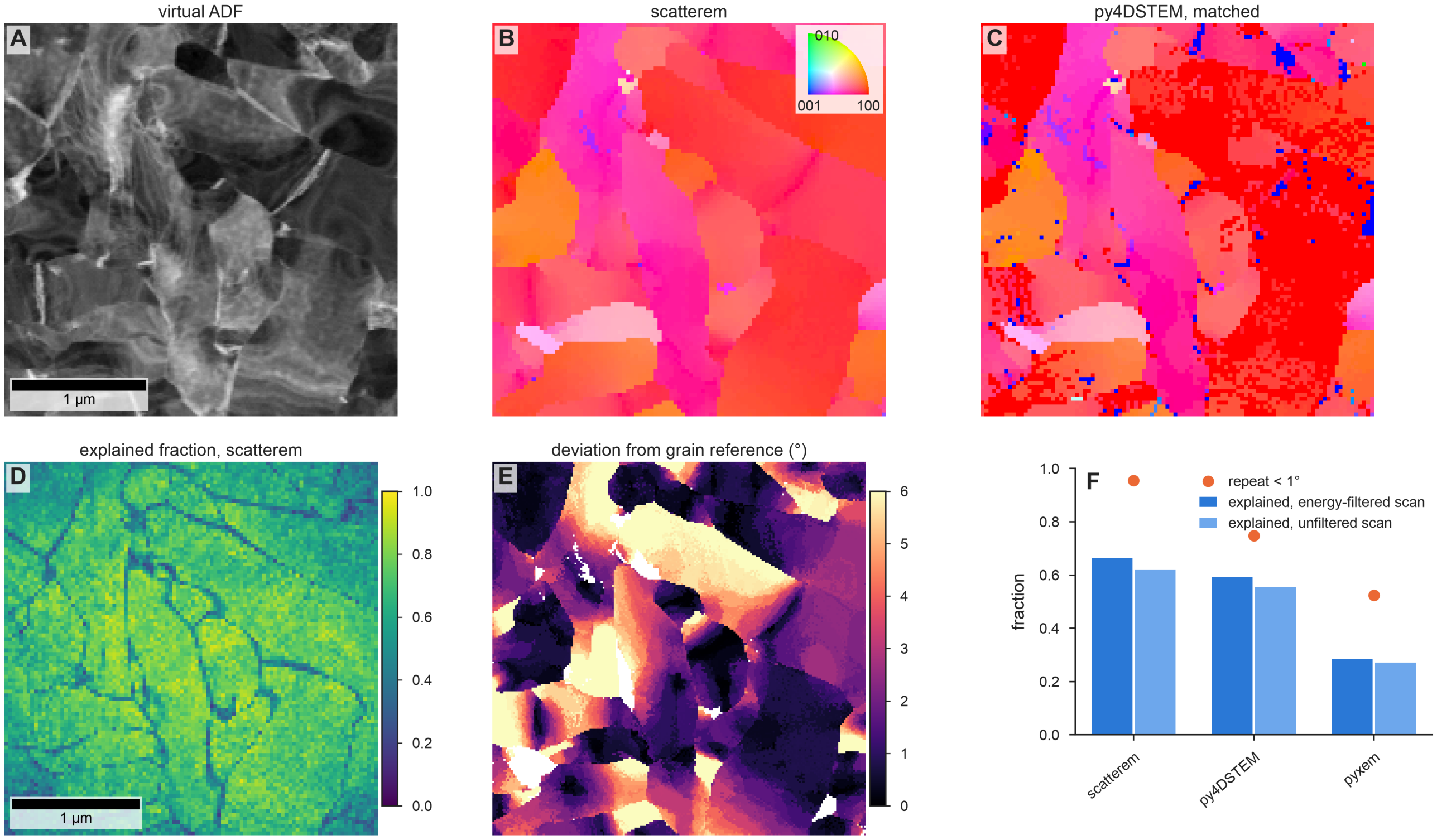

**Fig. 4. Orientation mapping of a bent $Sb_2Se_3$ film.** **A–E** show a 3 μm subregion ($200^2$ of the $320^2$ positions at 15 nm) in which the explained fraction is nearly uniform; toward the scan edges the misaligned precession pivot degrades the patterns. **F** is computed on the same subregion. **A**, Virtual annular dark field. **B**, **C**, Inverse pole figure maps along the beam (key in **B**) from `scatterem` on its 0.25° grid and from py4DSTEM with `scatterem`'s $\delta, \sigma_s, \omega$, both at every second position. **D**, Fraction of measured peaks explained by `scatterem`'s orientation. **E**, Deviation of each position from its grain's reference orientation. **F**, Explained fraction of `scatterem`, py4DSTEM with `scatterem`'s parameters and pyxem (on the dense patterns) for the energy-filtered and the unfiltered scan of the same area (bars), and fraction of positions whose orientation repeats within 1° between the two scans (dots).

On the central 3 μm subregion (Fig. 4) and identical peak lists, `scatterem` explains 66.3% of measured peaks (61.8% on the repeat scan), compared with 59.2% for py4DSTEM using `scatterem`'s selected $(\delta, \sigma_s, \omega)$ and 28.6% for pyxem on dense patterns (whole-scan metrics and native/earlier py4DSTEM settings show the same ranking; Supplementary Section S7.2). `scatterem` finds the beam closest to [100] in 42 of 44 grains, matching the out-of-plane texture reported for atomic-layer-deposited $Sb_2S_3$ (Wu et al., 2025). Between the two scans, `scatterem`'s 0.25° grid repeats within 1° at 95% of positions (median 0.06°), versus 75% (median 0.06°) for matched py4DSTEM and 52% for pyxem. Decomposed into components on well-explained positions, `scatterem`'s repeat difference has a median in-plane rotation of 0.03° (75th percentile 0.05°), while out-of-plane tilt is zero at most positions and 0.35° at the 75th percentile: in-plane rotations are resolved far below the grid step, whereas tilts remain grid-limited.

Single-orientation refinement via Eq. (7) repeats similarly to the coarse match (median 0.10°) and preserves the explained fraction, whereas joint point-process refinement via Eq. (9) degrades repeatability (median 0.88°) and explains fewer peaks (57.5%), with fitted $\sigma_q$ at its lower bound and $\sigma_I$ near its upper bound in one scan (Supplementary Section S7.2 and Table S5). We therefore display the unrefined 0.25° coarse match (matching throughput in Supplementary Section S7.2).

Segmenting the map into grains (neighbors within 2°, at least 200 positions) yields 44 grains covering 77% of the scan, with a median deviation of 2.1° from each grain's reference orientation (90th percentile 5.9°; Fig. 4 E). The deviation rotation axes concentrate around a single bending axis per grain (median principal eigenvalue 0.74 versus 0.34 for isotropic axes) lying in the film plane (median elevation 2.2°), closest to [001] in 32 grains and [010] in 12, never to out-of-plane [100]. Between the two scans, dominant bending axes agree within 10° in 93% of 43 matched grains (median 1.4°).

### 3.5 Au in an SEM: sparse event data from a Timepix3

To test our method on low-voltage, sparse event-driven diffraction data, we acquired a 30 kV transmission 4D-STEM scan of a 10 nm polycrystalline Au film on a SiN membrane in an SEM equipped with an ASI FeliS (Timepix3) detector (Supplementary Table S2). ASI Luna converts recorded events into the raw compressed sparse row (CSR) format of LiberTEM (Clausen et al., 2026), which we stream in small batches without materializing a dense 4D array (Supplementary Section S7.3 and Table S5). Our CSR reader is not part of `scatterem` 0.6.0; LiberTEM reads the format, and the reproduction notebooks read it with a small NumPy reader (You et al., 2026a).

At 30 kV, Bragg spots are weak and sparse: matched-filter detection calibrated against a Poisson background model leaves 87% of scan positions with at least four peaks after filtering spurious inner detections (Fig. 5 B; Supplementary Table S3). Fitting the reciprocal pixel size to four fcc Au rings places every ring within 0.5% of its theoretical radius (Fig. 5 E; calibration comparison and single-ring check in Supplementary Section S7.3 and Table S3).

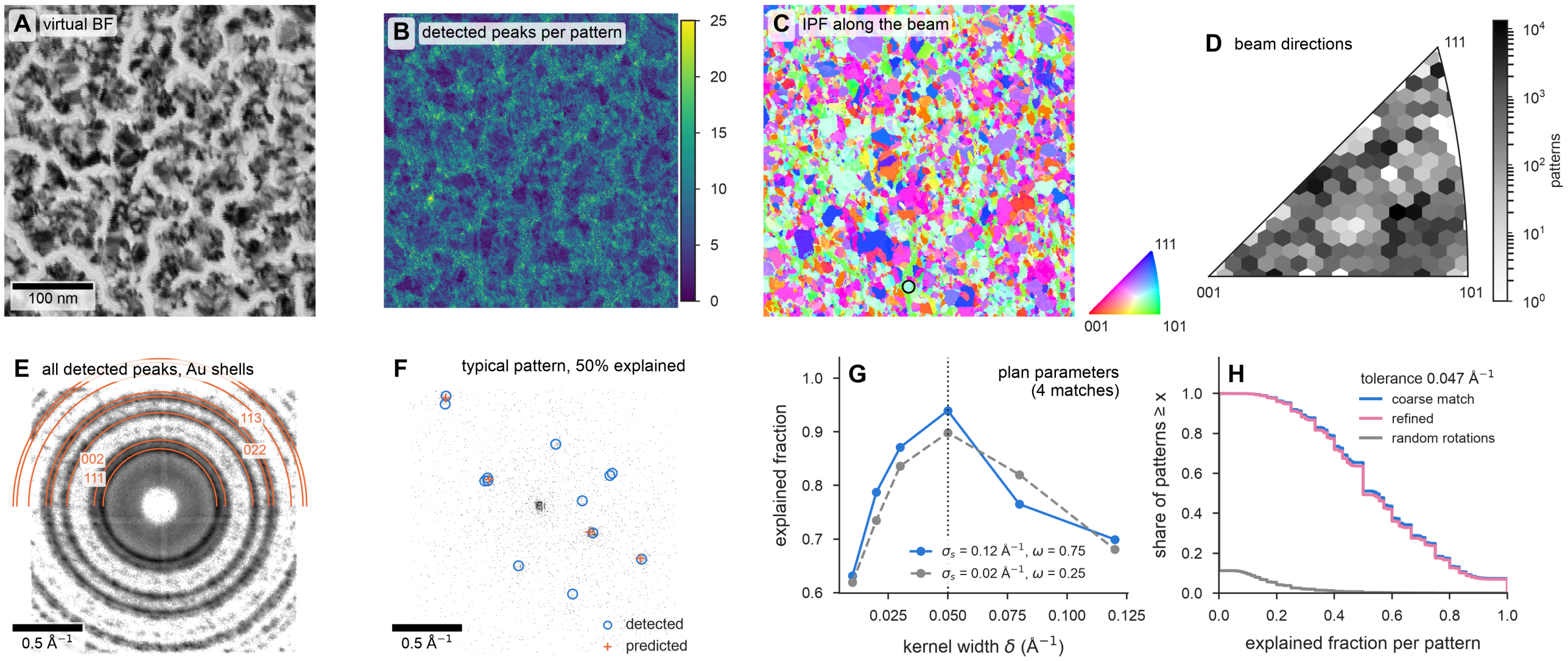

**Fig. 5. ACOM of a 10 nm Au film on SiN in an SEM at 30 kV.** $400^2$ positions at 1.004 nm, ASI FeliS (Timepix3, $512^2$ pixels). **A**, Virtual bright field. **B**, Detected peaks per pattern. **C**, Inverse pole figure (IPF) map along the beam after harmonic averaging (Fig. 6; key right of the map); the circle marks the pattern in **F**. **D**, Beam directions of the map in **C** in the standard triangle (log scale). **E**, Density of all detected peaks in reciprocal space, with the fcc Au shells at the fitted sampling (upper half). **F**, A typical pattern (explained fraction at the median) with its detected peaks and the reflections ($|s| < 0.05$ Å$^{-1}$) that its coarse orientation excites. **G**, Explained fraction of the plan-parameter search against $\delta$, at the selected and at the default $(\sigma_s, \omega)$. **H**, Share of patterns whose best match, coarse or refined, explains at least a given fraction of their peaks, against uniformly random rotations, at the tolerance of **G**. Scale bars, 100 nm in **A** (also for **B** and **C**) and 0.5 Å$^{-1}$ in **E** and **F**.

The parameter search (Section 2.7) with four matches per pattern selects a broad excitation-error width $\sigma_s$ consistent with a 10 nm foil at 30 kV (Fig. 5 G; Supplementary Table S4), explaining 93.9% of detected peaks (above default parameters; Supplementary Table S5). Indexing all patterns with at least four peaks runs at 7,700 patterns/s on one NVIDIA RTX A6000 GPU including plan construction, with single-orientation refinement via Eq. (7) adding about 2 s (Supplementary Table S5). Evaluated with a single orientation per pattern, the coarse best match explains a median of 55% of detected peaks (well above random rotations; Fig. 5 H), whereas two and four orientations explain most and nearly all peaks, respectively, pointing to overlapping grains or twin variants through the film thickness (Supplementary Table S5). Because Eq. (7) changes the explained fraction little and Eq. (9) lowers it (Supplementary Table S5), we display the unrefined coarse orientations in the baseline maps. The coarse beam directions show no strong out-of-plane texture, with fractions near $[001]$, $[101]$, and $[111]$ close to a uniform distribution (Fig. 5 D; Supplementary Table S5).

Because each 30 kV pattern contains only a few peaks, single-pattern indexing produces noisy maps with unindexed voids. Adjacent probe positions (about 1 nm apart; Supplementary Table S2) often sample the same grain, so local spatial pooling can boost signal-to-noise ratio if it avoids blurring across grain boundaries. To avoid circular evaluation on smoothed peaks, we use binomial thinning of the single-electron Timepix3 counts to split every pattern into two statistically independent half-dose realizations, half A and half B. Each pooling method sees only half A to estimate orientations and is scored on how many held-out half-B peaks those orientations explain (hyperparameters tuned on the upper scan rows, scored on the held-out lower rows at positions with at least three half-B peaks; Supplementary Table S5). We compare three strategies (Fig. 6;

full mathematical formulations in Supplementary Section S7.3 and Table S4): (1) *NLSTEM* (Yang et al., 2026; Brewick et al., 2019), which averages sparse events within a $5 \times 5$ window passing a PCA chi-square similarity test; (2) *non-local harmonic averaging*, which averages normalized harmonic coefficients $X_i$ over the same $5 \times 5$ window with similarity weights $\exp(-(1 - s_{ij})/h)$ from the real two-sided spectral inner product $s_{ij}$, strongly suppressing neighbors across grain boundaries; and (3) a pattern-independent *Markov random field (MRF)* selector that chooses among per-pixel candidates under a truncated linear neighbor misorientation penalty.

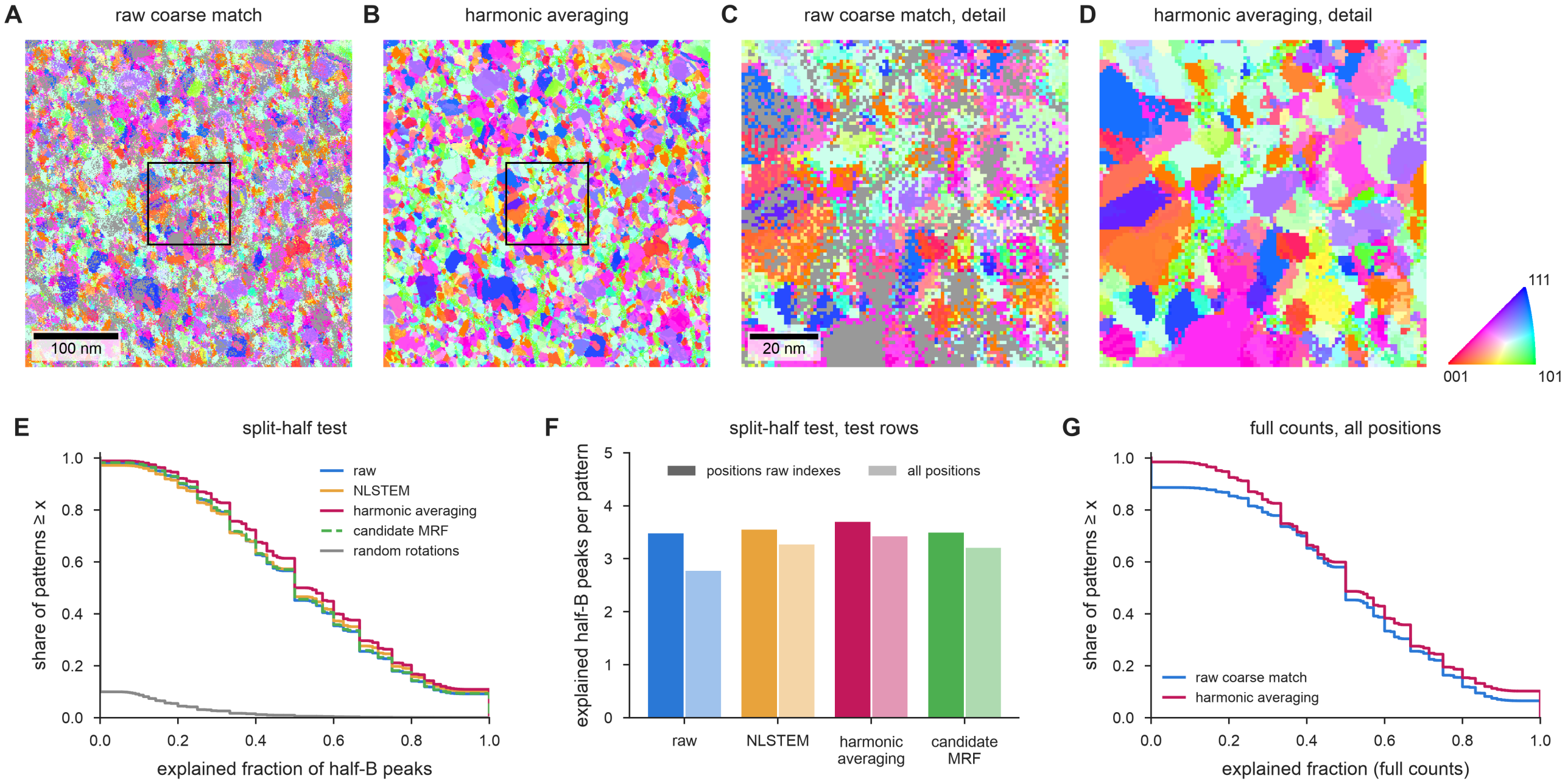

**Fig. 6. Harmonic averaging of the Au patterns of Fig. 5. A**, IPF map of the coarse best match of each pattern; gray, fewer than four peaks. **B**, IPF map after harmonic averaging. **C**, **D**, The boxed $100^2$ region of **A** and **B** (key right of **D**). **E**, Split-half test on the test rows, at the positions that the raw match indexes: share of patterns whose half-A orientation explains at least a given fraction of the half-B peaks, for the raw match, NLSTEM, harmonic averaging, the candidate MRF and random rotations. **F**, Mean number of half-B peaks explained per pattern, at those positions and at all test positions. **G**, Explained fraction on the full counts, at all positions with at least three peaks. This score favors the raw match, which was fitted to the same peaks. Scale bars, 100 nm in **A** (also for **B**) and 20 nm in **C** (also for **D**).

Non-local harmonic averaging achieves the largest gain on held-out half-B peaks (Fig. 6 E–F): across positions indexed by the raw matcher, it explains a mean of 3.70 held-out peaks per pattern versus 3.48 for the raw match, with NLSTEM and MRF in between and random orientations near zero (Supplementary Table S5). Harmonic averaging also assigns orientations to the 20% of low-count test positions that the raw matcher leaves unindexed, raising the mean held-out peaks explained across all test positions (with the same ranking on the tuning rows; Fig. 6 F; Supplementary Table S5). At half dose, NLSTEM’s chi-square test averages nearly all neighbors in the $5 \times 5$ window (Supplementary Table S5), showing that dense PCA features struggle to separate grains at very low counts. On the full-dose scan (with a lower detection threshold; Table S3), non-local harmonic averaging completes in 12 s on one NVIDIA RTX A6000 GPU and produces compact grains with sharp boundaries compared with the noisy raw map (Fig. 6 B, D). Because the split-half test scores orientations rather than boundary positions, we have not tested whether harmonic averaging shifts grain boundaries.

### 3.6 NiAl–Cr(Mo): lattice rotations in a deformed composite

In the last dataset, we map local lattice rotations caused by creep deformation in a directionally solidified eutectic NiAl–Cr(Mo) in situ composite ($Ni_{30.6}Al_{36}Cr_{31.4}Mo_2$ (Titz et al., 2024); B2 NiAl and bcc Cr(Mo) lamellae). A specimen was crept at 750 °C and 250 MPa to 5% strain and cooled under load, and a TEM lamella was extracted parallel to the stress axis by focused ion beam milling (full specimen preparation in Supplementary Section S7.4). We recorded five $1024 \times 1024$ scans at a 6.01 nm step without hardware precession or an energy filter: one with the beam on axis and four tilted by about 9 mrad along $\pm x$ and $\pm y$ (Supplementary Table S2). After registering the tilted scans to the untilted scan via virtual annular dark-field phase correlation and correcting residual descan, we summed the five tilts per scan position as multi-angle precession electron diffraction (MAPED) (Ribet et al., 2025), yielding a median of 12 detected disks near one $\langle 111 \rangle$ zone (Fig. 7 B). A spatially varying ring calibration places the $\{110\}$, $\{211\}$, and $\{220\}$ disks within about 1% of their B2 radii across 90% of positions (preprocessing and calibration details in Supplementary Section S7.4 and Table S3). Because B2 NiAl and bcc Cr(Mo) share identical kinematic patterns near $\langle 111 \rangle$, we match all patterns to B2 NiAl as the common cubic lattice. With plan parameters selected on 3,000 patterns (Supplementary Table S4), coarse matching and single-orientation refinement (Eq. (7)) index all 1,007,012 common-field patterns in 174 s on one NVIDIA RTX A6000 GPU.

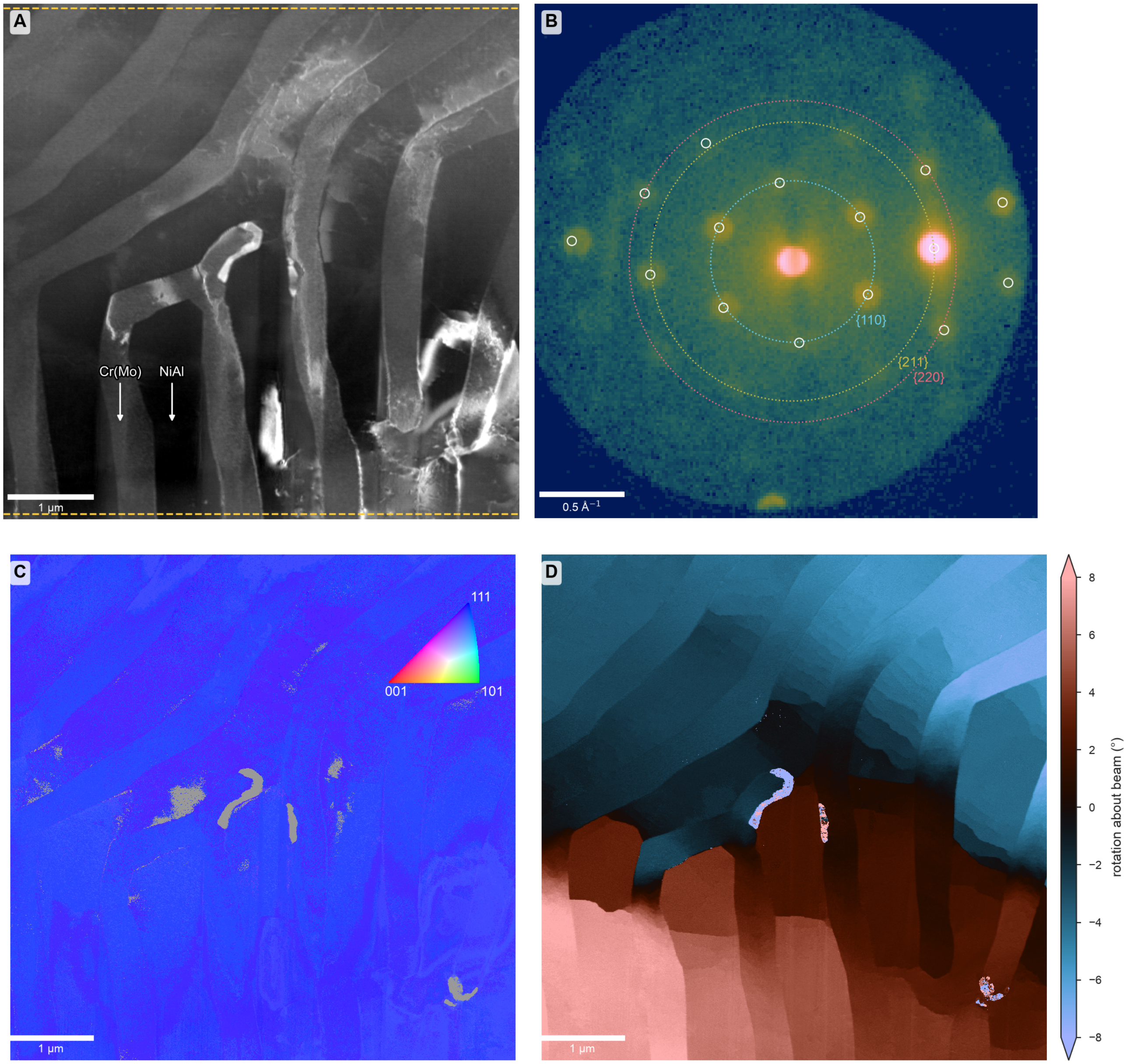

**Fig. 7. Lattice rotations in a deformed NiAl–Cr(Mo) composite, from five $1024 \times 1024$ scans at different beam tilts.** **A**, Virtual annular dark field of the untilted scan (8 to 90 pixels from the beam); dashed, the rows of the common field of the five scans; arrows, a Cr(Mo) lamella (brighter) and the NiAl matrix (darker). **B**, Mean of the $5 \times 5$ untilted patterns around one scan position inside a uniform domain, near the $\langle 111 \rangle$ zone (log scale); circles, disks detected in the summed center pattern; dotted, the $\{110\}$, $\{211\}$ and $\{220\}$ rings of the local calibration. **C**, Inverse pole figure map along the beam (key inset); gray, more than 10° from the mean orientation of the field. **C** and **D** show the sum of the five tilts. **D**, Rotation about the beam relative to the mean orientation of the field. Scale bars, 1 μm in **A**, **C**, **D**, and 0.5 $Å^{-1}$ in **B** (local calibration).

Because the whole field lies within a few degrees of one zone, the inverse pole figure colors hardly change (Fig. 7 C; 1.3% of the positions lie more than 10° from the mean and are shown in gray). We therefore express every orientation relative to the mean orientation of the field, with the 180° rotation about the beam treated as a symmetry because a zone-axis pattern cannot resolve it, and map the rotation about the beam, $\omega_z$ (Fig. 7 D).

This component follows from the azimuths of the disks and is precise: the differences between neighboring scan positions imply a noise of 0.12° per pattern, against 0.19° for the untilted scan alone. Real rotation gradients between neighbors add to these differences, so 0.12° is an upper bound on the noise. The summed map agrees with the map of the untilted scan alone to a median of 0.16° (correlation 0.997, offset 0.03°), so registration and summation add no measurable rotation. Because the untilted scan is one of the five, this comparison is not independent, and we have not tested the accuracy of $\omega_z$ against a known rotation. The map resolves domains of nearly constant $\omega_z$, separated by boundaries across which the lattice rotates by 1 to 4° within a few scan steps, and a rotation of about 10° between the curved lamellae in the upper part of the field and the straight lamellae below them. The tilt of the beam direction is resolved much less well (median 4° from the mean, 8° for the untilted scan alone), because it rests on which reflections are excited; one zone-axis projection maps the in-plane rotation, not the full misorientation.

Previous studies of creep in NiAl–Cr(Mo) in situ composites have mainly reported the formation of subgrains in the NiAl matrix, mostly at 900 °C or above. In a related directionally solidified NiAl–Mo composite crept at 900 °C, Dudová et al. (2011) observed subgrain boundaries in the NiAl matrix and dislocations in the Mo fibers, but no comparable subgrain structure within the fibers even after 35% creep strain. After creep to 5% strain at 750 °C and 250 MPa, subgrain boundaries are also evident in the NiAl matrix of the NiAl–Cr(Mo) composite (Fig. 7 C). The alignment of the subgrains is associated with a pronounced lattice rotation (Fig. 7 D), which suggests that the deformation of the matrix was more localized than reported at higher temperatures. The Cr(Mo) lamellae also show strong plastic deformation and large lattice rotations. These local orientation differences suggest that subgrains may also have formed in the Cr(Mo) phase. Individual Cr(Mo) lamellae contain small regions whose orientation differs markedly from that of the surrounding lamella. Such regions are absent in as-cast specimens, which suggests that they developed during creep.

## 3.7 Supplementary results

Four additional validation studies appear in the Supplementary Material alongside complete parameter tables (Section S4) and extended methodological, experimental, and limitation diagnostics (Sections S6–S8). Simulated low-angle Au bicrystals (0.1° to 2.0° Supplementary Section S1, Fig. S1) quantify boundary resolution: joint point-process refinement measures twist boundaries with a median absolute error of 0.005° (80% detected; 100% after Eq. (7)) and recovers tilt boundaries far more accurately than Eq. (7), though very small out-of-plane tilts can be overestimated. On a multiply twinned Cu nanotetrahedron (CuTd; Supplementary Section S2, Fig. S2, Table S6), `scatterem` and py4DSTEM explain nearly identical peak fractions (29.5 and 30.4%, both above pyxem) while `scatterem` matches 35 to 2,080 times faster; their single best matches agree within 2° at only 40.2% of positions along overlapping twin lamellae, yet both recover the same domain topology and two $\Sigma 3$ boundaries near 60°. An unprecessed in situ heating frame of $Sb_2Se_3$ illustrates how sparse axial excitation limits single-frame indexing (Supplementary Section S3), and a multi-grain AuAgPd nanowire benchmark compares `scatterem` and py4DSTEM under strong grain overlap (Supplementary Section S5).

# 4 Discussion

Across four experimental 4D-STEM datasets spanning diverse crystal symmetries, thicknesses, and detector modalities (Section 3 plus CuTd and AuAgPd in Supplementary Sections S2 and S5), our analytic harmonic matcher explains at least as many measured Bragg peaks as py4DSTEM on identical peak lists and more than pyxem on dense patterns, while matching the complete Laue-group fundamental domain 35 to 2,080 times faster than py4DSTEM on the CuTd frame (Supplementary Table S6). We did not compare with ASTAR or dictionary indexing. This speed-up reflects the compact representation: each pattern is encoded once into an $(S, K)$ matrix of complex harmonics, after which one batched contraction and one inverse FFT score all zone axes and in-plane angles simultaneously. Because matching is fast, the three-dimensional grid search over $(\delta, \sigma_s, \omega)$ (Section 2.7) becomes routine even though it rebuilds the template bank and re-indexes at every grid point.

Neither internal correlation scores nor inter-code agreement guarantees ground-truth accuracy. On both AuAgPd and CuTd (Supplementary Sections S5 and S2), `scatterem` and py4DSTEM explain nearly the same fraction of measured peaks yet disagree on the primary orientation at many positions because overlapping grains or twin variants allow each matcher to pick a different valid component. Moreover, the explained fraction is evaluated against a kinematic model that over-predicts weak reflections in dynamical specimens (Supplementary Section S5). The multi-grain simulation benchmark (Section 3.2) measures true orientation recovery directly for fcc Au columns: `scatterem` and py4DSTEM recover isolated single grains within seed-to-seed spread, while `scatterem`’s normalized harmonic correlation recovers more grains with fewer spurious predictions when grains overlap. Even so, all single-view methods lose recall with increasing overlap (at $L = 5$, `scatterem`’s coarse match recovers about half of the grains and py4DSTEM fewer than a third; Table 1) as patterns carry fewer detected peaks per grain. Resolving heavily overlapping columns therefore requires higher peak sensitivity per pattern or coupling multiple tilt views via three-dimensional crystallographic tomography (companion study, in preparation).

We identify four physical and algorithmic limitations of template-based orientation mapping:

First, under the *Friedel (180°) in-plane ambiguity*, rotating a pattern by 180° about the beam leaves the beam direction unchanged and produces identical zero-order Laue zone positions, leaving only the Laue-circle intensity asymmetry between $\boldsymbol{g}$ and $-\boldsymbol{g}$ to distinguish the two branches. On 5–60 nm Bloch-wave Au patterns, the coarse match picks the wrong branch in 6.3% of unprecessed patterns (2.5% with 1° precession). Although intensities at the true orientation identify the correct branch, the wrong branch returned by the matcher tilts 2–4° away (median 3.0°) so its Laue circle mimics the measured asymmetry; local Bloch-wave re-scoring therefore fixes only one third of errors without precession while breaking some correct matches (Supplementary Section S8.1 and Table S5). Resolving the branch reliably requires knowing the specimen tilt more accurately than the matcher provides; zone axes with a crystallographic two-fold axis along the beam are unaffected.

Second, the *reliability metric* $1 - C_2/C_1$ measures the margin against the strongest competing zone axis more than 5° away. While useful for masking vacuum or poorly indexed boundaries, it is not a calibrated posterior probability because some zone axes are intrinsically ambiguous under kinematic diffraction (Morawiec & Bouzy, 2006), so it should not enter spatial regularization as a probabilistic weight without explicit calibration.

Third, *gradient refinement bias* affects Eq. (7) through two mechanisms (detailed diagnostics in Supplementary Section S8.2 and Table S5). On noise-free 50 Å single-grain Au patterns initialized at exact ground truth, ungated gradient ascent drifts by a median of 0.76° while strictly raising Eq. (7) in every pattern, because tilting slightly off a dense zone axis moves weak peripheral reflections out of the Bragg condition and shrinks the normalization denominator faster than the numerator. In multi-grain patterns, dose sharing leaves only a subset of each grain’s reflections above detection threshold, and matching an incomplete peak list against a complete single-grain template amplifies this tilt bias. The smooth excitation gate of Eq. (7) preserves single-grain recovery on detected peak lists within 0.4 percentage points (versus 14–28 percentage points lost without the gate), but removes neither the underlying noise-free drift nor multi-grain cross-talk for $L \geq 2$ (Section 3.2). Removing the orientation-dependent denominator via the marked Poisson point-process likelihood (Eq. (9)) avoids most multi-grain recall loss and lowers median error below the coarse match across all $L$ (Supplementary Section S8.2 and Table S5).

Fourth, *kinematic intensity models limit joint point-process refinement* (Eq. (9)) in dense dynamical overlaps and thick experimental specimens (detailed diagnostics in Supplementary Section S8.3 and Table S5). On four and five overlapping Bloch-wave grains, Eq. (9) loses 6–9% of coarse matches in the worst runs as the hyperparameter fit drives $\sigma_I$ near its upper bound and collapses the scan-level excitation width. Replacing kinematic intensities in Eq. (9) with precomputed Bloch-wave lookup tables restores single-grain recovery and cuts median error to 0.14–0.19°, confirming dynamical intensity redistribution as the cause, though table precomputation currently takes hours on CPU. Consistently, kinematic Eq. (9) does not improve over coarse matching or Eq. (7) on the four thick or dynamical experimental datasets (AuAgPd, CuTd, 30 kV Au SEM, and $Sb_2Se_3$): its fitted $\sigma_q$ and $\sigma_I$ hit boundary constraints (Supplementary Table S5), and the likelihood is also sensitive to systematic peak-position offsets (Supplementary Section S8.3). For experimental datasets, we therefore recommend the coarse harmonic match or single-orientation refinement via Eq. (7), keeping the normalizer bias above in mind.

Several extensions follow naturally. Iterative peak attenuation currently uses the primary plan's reflection table across passes and can be made fully phase-aware for multi-phase samples. Adding a fast two-beam or Bloch-wave intensity model to template weights and Eq. (9) would curb unsupported reflections in thick crystals (Supplementary Section S5), and multiplying $U_{\boldsymbol{g}}$ by a Debye–Waller factor $\exp(-B\,|\boldsymbol{g}|^2/4)$ would allow thermal vibration damping to be tested directly on heated in situ specimens. Finally, electron probe size, specimen thickness, and scan alignment limit the spatial resolution of an ACOM map (Barnard et al., 2017) independently of angular matching precision (so both should be reported), while sub-pixel Bragg disk localization (Folastre et al., 2024) can improve input peak precision for any peak-based matcher.

## 5 Conclusions

We developed and benchmarked a harmonic ACOM matcher in `scatterem` that encodes measured Bragg peak lists and kinematic templates analytically as azimuthal Fourier coefficients on crystal radial shells, scoring all zone axes in the Laue-group fundamental domain and all in-plane angles simultaneously via a batched contraction and inverse FFT. On one NVIDIA H200 GPU, matching reaches up to $2.4 \times 10^5$ patterns/s on a 2° fcc plan after plan construction, and runs 35 to 2,080 times faster than py4DSTEM on the CuTd benchmark while explaining at least as many measured peaks as py4DSTEM across experimental datasets ($WS_2$, $Sb_2Se_3$, CuTd, and AuAgPd). In ground-truth fcc Au overlap simulations, the coarse matcher performs on par with py4DSTEM on single grains and recovers more overlapping grains with fewer spurious orientations, while joint point-process refinement lowers angular error. On sparse 30 kV SEM data of a Au film, non-local harmonic averaging explains more held-out peaks (3.70 versus 3.48 per pattern) than single-pattern matching and indexes 20% of previously unindexed positions; on a $10^6$-pattern MAPED scan of a crept NiAl–Cr(Mo) composite, the matcher resolves in-plane lattice rotations with a neighbor-difference noise bound of 0.12°.

Four limitations remain visible in our benchmarks: the Friedel 180° branch ambiguity, non-probabilistic correlation ratios, normalization bias in single-orientation refinement (Eq. (7)), and the breakdown of kinematic intensities during joint point-process refinement (Eq. (9)) of thick dynamical specimens. While Eq. (9) addresses normalization bias in thin simulated overlaps, fast dynamical intensity models and tilt-resolved disambiguation of the Friedel branch remain open. Because the native PyTorch path is differentiable up to the discrete argmax step and shares its forward model and coordinate conventions with `scatterem`'s tomographic reconstruction modules, it provides a direct basis for three-dimensional orientation mapping.

## Acknowledgments

During this work, the authors used the AI coding assistants Claude Code (Anthropic; Claude Opus 5 models) and Codex (OpenAI; GPT-6 models) to write and test analysis and plotting code, to run and track computations, and to edit the manuscript text. The authors directed this work, reviewed all code, results and text, and take full responsibility for the content of this article. All figures show measured or simulated data processed by this code; no image was generated or altered by a generative AI model. The authors gratefully acknowledge the scientific support and HPC resources provided by the Erlangen National High Performance Computing Center (NHR@FAU) of the Friedrich-Alexander-Universität Erlangen-Nürnberg (FAU). The hardware is partially funded by the German Research Foundation (DFG). We acknowledge the CENEM microscopy facility.

### Funding

This work received funding from the European Research Council (ERC) under the Horizon Europe research and innovation program (grant agreement No. 101164581, project HyperScaleEM) and from the Deutsche Forschungsgemeinschaft (DFG, German Research Foundation) through the Research Training Group GRK 3103 *CorMic: Korrelative Materialmikroskopie – Von nanostrukturierten funktionalen Filmen zu hierarchischen Funktionsmaterialien* (project number 537140136) and the Collaborative Research Center CRC 1719 *ChemPrint* (project number 538767711). The study of the NiAl–Cr(Mo) composite was supported by the Deutsche Forschungsgemeinschaft (project number 491441582).

### Author contributions

S.Y., J.M. and J. Boehmer contributed equally to this work. **Shengbo You:** Investigation. **Jonas Metz:** Data curation, Investigation. **Johannes Boehmer:** Data curation, Investigation. **Mingjian Wu:** Conceptualization, Methodology, Project administration, Software, Supervision, Validation, Visualization, Writing – original draft, Writing – review & editing. **Johannes Will:** Conceptualization, Funding acquisition, Resources, Supervision. **Jan Vollhüter:** Data curation, Formal analysis, Investigation. **Steffen Neumeier:** Funding acquisition, Resources, Supervision. **Pei-Chun Liao:** Data curation. **Julien Bachmann:** Funding acquisition, Resources, Supervision. **Erdmann Spiecker:** Funding acquisition, Resources, Supervision. **Philipp M. Pelz:** Conceptualization, Funding acquisition, Methodology, Project administration, Resources, Software, Supervision, Validation, Visualization, Writing – original draft.

### Data and code availability

The ACOM module is part of the open-source `scatterem` package (Apache-2.0) (You, Palatkin, et al., 2026), available at github.com/`scatterem`/`scatterem`. The results of Figs. 4–7 were reproduced with `scatterem` version 0.6.0 (doi:10.5281/zenodo.24772844); the other results were computed with earlier development commits of its ACOM module. A reproduction repository holds marimo notebooks that reproduce Figs. 4–7 on a GPU on molab from the deposited data (You et al., 2026a) (github.com/ECLIPSE-Lab/acom2d-reproduce, doi:10.5281/zenodo.24772846). The notebooks read the deposited files from a Hugging Face mirror of the Zenodo records (huggingface.co/datasets/philipp-pelz/acom2d-paper, tag v1.0).

The $WS_2$ and AuAgPd data sets are the public py4DSTEM tutorial data (Savitzky et al., 2021; Ophus et al., 2022); our Bragg peak lists and orientation maps of both are available from Zenodo (doi:10.5281/zenodo.24289986) (You et al., 2026b). The raw 4D-STEM data of the two $Sb_2Se_3$ scans, with their Bragg peak lists, calibration and the orientation maps of Fig. 4, are available from Zenodo (doi:10.5281/zenodo.24723074) (You et al., 2026c). The sparse Timepix3 frames of the Au film scan in the SEM (LiberTEM `raw_csr` format), with the Bragg peak lists and orientation maps of Fig. 5 and Fig. 6, are available from Zenodo (doi:10.5281/zenodo.24289984) (You et al., 2026d). The Bragg peak lists, calibration and orientation maps of the NiAl–Cr(Mo) data set (Fig. 7) are available from Zenodo (doi:10.5281/zenodo.24723076) (You et al., 2026e). Its raw 4D-STEM data (five $1024 \times 1024$ scans) are available from the corresponding authors on reasonable request. The raw 4D-STEM data of the Cu nanotetrahedron (tilt m0), with its Bragg peak list, calibration and the orientation maps of all three codes, are available from Zenodo (doi:10.5281/zenodo.24289982) (You et al., 2026f). The simulated data sets of Section 2.10 are not deposited; the benchmark scripts regenerate them.

# Supplementary Material for: Automated crystal orientation mapping by analytic azimuthal-harmonic correlation of sparse Bragg peak lists

Shengbo You[1,†], Jonas Metz[1,†], Johannes Boehmer[1,†], Mingjian Wu[1]*, Johannes Will[1], Jan Vollhüter[2], Steffen Neumeier[2], Pei-Chun Liao[3], Julien Bachmann[3], Erdmann Spiecker[1], Philipp M. Pelz[1]*

[1]Institute of Micro- and Nanostructure Research (IMN) and Center for Nanoanalysis and Electron Microscopy (CENEM), Department of Materials Science and Engineering, Friedrich-Alexander-Universität Erlangen-Nürnberg (FAU), Cauerstraße 3, 91058 Erlangen, Germany

[2]Lehrstuhl für Werkstoffwissenschaften (Allgemeine Werkstoffeigenschaften), Department of Materials Science and Engineering, Friedrich-Alexander-Universität Erlangen-Nürnberg (FAU), Martensstraße 5, 91058 Erlangen, Germany

[3]Chemistry of Thin Film Materials, Section Materials Chemistry, Department of Chemistry and Pharmacy, Friedrich-Alexander-Universität Erlangen-Nürnberg (FAU), Cauerstraße 3, 91058 Erlangen, Germany

†These authors contributed equally to this work.

*Corresponding author: Mingjian Wu. Email: mingjian.wu@fau.de. Philipp M. Pelz. Email: philipp.pelz@fau.de.

**Conflict of interest:** The authors declare none.

Here we present four supporting studies, the parameter and result tables for the main text, and extended methodological and diagnostic details. First, we test how small a grain-boundary misorientation the algorithm can resolve using simulated Au bicrystals (Section S1). Next, we compare `scatterem`, py4DSTEM, and pyxem on an experimental multiply twinned Cu nanotetrahedron (Section S2), and we analyze an unprecessed in situ crystallization frame of the $Sb_2Se_3$ film alongside a simulated stand-in for testing denoising and disk-detection methods (Section S3). In Section S4, we summarize the tables listing all acquisition, calibration, peak-detection, and matching parameters, supplementary benchmark results, and Laue-group zone-axis counts. We then compare `scatterem` and py4DSTEM on a multi-grain AuAgPd nanowire (Section S5). Finally, Section S6 provides implementation, optimization, simulation-setup, and throughput details; Section S7 compiles extended experimental calibration, shell-clustering, spatial-pooling, and specimen preparation notes; and Section S8 gives detailed diagnostic tests of the Friedel ambiguity, gradient refinement drift, and kinematic intensity limits. Equation, section, and figure numbers without the prefix S refer to the main text.

## S1 Ground truth: low-angle boundaries

To determine how small a grain-boundary misorientation the algorithm can resolve, we simulated bicrystals with known ground-truth orientations. Each phantom consists of a single 10 nm thick fcc Au layer scanned over $64 \times 64$ probe positions and split down the middle into two halves. The left half is assigned a random base orientation, and the right half is rotated away from it by a prescribed angle $\theta \in \{0.1, 0.25, 0.5, 1, 2\}^\circ$, either about the incident beam direction (twist boundary) or about an in-plane axis (tilt boundary). Diffraction patterns are generated using both the kinematic and Bloch-wave forward models, rendered with Poisson noise, and processed with the matched-filter peak detector of the main text (Ground-truth simulations). We match the resulting peak lists in `scatterem` on a $0.25^\circ$ zone-axis grid and refine the orientations continuously. For each half, we compute the symmetry-aligned mean orientation over all probe positions more than three columns away from the boundary, and we measure the boundary misorientation as the angle between the two half-crystal means (Fig. S1). A boundary is counted as detected when the measured angle exceeds three times the standard error of the mean and lies within 50% of the true angle $\theta$.

We tested 4 base orientations across the two forward models (1 Bloch-wave and 3 kinematic cases). One kinematic base orientation is not indexed at any boundary angle, leaving a median orientation spread of $17^\circ$ within each half; we exclude it because it reflects the single-grain indexing failure rate already measured in the main text (Ground truth: overlapping grains). Across the remaining three base orientations, we compare the coarse match, single-orientation gradient refinement via Eq. (7), and joint point-process refinement via Eq. (9); all pooled errors, detection rates, and per-angle measurements are compiled in Table S8. Both refinement methods recover twist boundaries accurately across most angles, with a median absolute error of $0.005^\circ$ for joint refinement and $0.008^\circ$ for Eq. (7). Single-orientation refinement detects every twist boundary, whereas joint refinement detects 80% of them because it overestimates three of the smallest twist boundaries (Table S8). Out-of-plane tilt boundaries are harder to measure. Below $1^\circ$, single-orientation refinement stays close to the discrete zone grid and reads the smallest tilts as nearly zero, detecting only 33% of the tilt boundaries. Joint refinement recovers tilt magnitudes much more accurately (median relative error 5% and 93% detected), missing only the $0.1^\circ$ Bloch-wave tilt, which it overestimates (Fig. S1 A; Table S8).

This difference between twist and tilt sensitivity follows directly from the diffraction geometry. An in-plane rotation shifts every Bragg spot azimuthally by the same angle, whereas a small out-of-plane tilt mainly changes which reflections are excited while leaving spot positions nearly unchanged. Even the coarse harmonic match resolves twist boundaries from $1^\circ$ upward because the in-plane angle is interpolated between azimuthal correlogram samples, whereas its tilt estimates remain limited by the discrete zone-axis grid across all angles tested (Fig. S1 B; Table S8).

These simulations represent an upper bound on boundary precision under idealized conditions, where each uniform, perfectly calibrated half contains 1856 probe positions that average down the per-position orientation spread (Fig. S1 C; Table S8). Continuous refinement works well on these synthetic single-grain halves, unlike on the experimental repeat scans of the bent $Sb_2Se_3$ film in the main text, where continuous lattice curvature, residual calibration error, and sparser patterns leave a per-position in-plane precision of $0.03^\circ$ and a grid-limited tilt precision. In practical measurements, the small lattice rotations around isolated dislocations (below $0.1^\circ$ over tens of nanometers) remain below this per-position noise floor, whereas collective dislocation walls and low-angle grain boundaries produce larger rotations that can be mapped.

## S2 CuTd: a twinned nanotetrahedron

We compared `scatterem`, py4DSTEM, and pyxem on an experimental 4D-STEM scan of a multiply twinned Cu nanotetrahedron (CuTd; Fig. S2 and Table S6). Because the particle is thick, standard peak detection with a threshold relative to the bright central beam finds a median of only two Bragg peaks per pattern. Masking the central beam and applying a high-pass matched filter with a fixed threshold increases this to a median of about 14 peaks per pattern inside the particle while keeping the surrounding vacuum clear of false detections (Table S3). We calibrated the reciprocal-space pixel size by fitting five fcc Cu diffraction rings; the resulting spacing is several percent smaller than a single-ring calibration from the $\{111\}$ ring of the mean pattern (Table S3). The single-ring calibration check of the main text (Calibration check) is inconclusive because the $\{111\}$ ring is broader than the target tolerance. All three codes were evaluated at the same $1^\circ$ angular step (Table S4).

On the same peak list, `scatterem` and py4DSTEM explain nearly identical fractions of the measured peaks, and both explain more peaks than pyxem on the dense diffraction patterns. Random orientations explain less than 1% (Table S6). Depending on the compute device and template plan, `scatterem` matches 35 to 2,080 times faster than py4DSTEM, and single-orientation gradient refinement via Eq. (7) adds 0.3 s across all patterns (Table S5). Even though the two sparse codes explain almost the same share of peaks, their single best orientations agree within $2°$ at only 40.2% of scan positions (median misorientation and zone-axis agreement in Table S5). In the pairwise misorientation map (Fig. S2 I), most disagreements lie along the twin lamellae. Where the electron probe crosses a $\Sigma 3$ twin boundary in projection, both twin variants contribute reflections to the diffraction pattern, and the two codes can pick opposite variants as their first match; in those overlapping regions, neither single-orientation map captures both variants.

To check whether the orientation maps recover the twin geometry, we segmented each map into contiguous domains by merging neighboring pixels within $3°$ and keeping domains larger than 150 pixels. For `scatterem`, this segmentation finds five domains with small internal orientation spreads (Table S5). Two boundaries between adjacent domains match $\Sigma 3$ twin relationships, with misorientations within $1.4°$ of $60°$ and rotation axes close to $\langle 111 \rangle$ (Table S5). Applying the same thresholds to py4DSTEM finds the same five domains and two adjacent $\Sigma 3$ boundaries near $60°$. In both maps, the deviations from $60°$ lie well inside the Brandon criterion of $15°/\sqrt{3} \approx 8.7°$ (Brandon, 1966). The pyxem map is noisier from pixel to pixel and segments into only three small, non-adjacent domains under the same thresholds.

The `scatterem` maps, metrics, and domain analysis above use single-orientation gradient refinement via Eq. (7). Refining two stored matches per pattern jointly with the point-process model of Eq. (9) gives a similar explained peak fraction and a similar agreement with py4DSTEM on this thick, dynamically scattering particle, but the resulting orientation map is about twice as rough from pixel to pixel (Table S5).

## S3 An unprecessed in situ frame

The $Sb_2Se_3$ dataset of the main text also includes one frame from an in situ crystallization series recorded at 157 °C by energy-filtered nanobeam diffraction without beam precession (Table S2; 4.3 µm field of view). An earlier py4DSTEM analysis of this frame had given implausible in-plane orientations. Three of the five defective pixels in the detector mask saturate at 65,535 counts in every pattern and are zeroed before processing. Compared with the precessed scans, the direct beam is narrower and the Poisson noise control sets a lower detection threshold (Table S3; Table S9). Although about one fifth of the scan covers crystalline ribbons (Fig. S3 A), individual patterns inside those ribbons contain very few strong Bragg spots, and the brightest reflections frequently lie on a single systematic row passing through the direct beam (Fig. S3 B; Table S9). The remaining detections come from amorphous speckle, which a Poisson noise control does not reject because it is real scattered intensity. Because a single systematic row fixes the row azimuth and spacing while leaving crystal rotation about the row unconstrained, single-position patterns cannot determine the full orientation regardless of the matching algorithm.

Summing 4 × 4 neighboring patterns (giving a 34 nm effective step) reinforces the crystalline Bragg reflections while averaging down the amorphous speckle, raising the median peak count on crystalline positions to three times that on amorphous positions (Fig. S3 C; Table S3; Table S9). The iterative affine calibration from the static scans finds no optimum near the camera length of the precessed data. Sweeping a wider range of reciprocal pixel sizes produces a clear peak in the explained peak fraction at $\Delta k = 0.0216$ $Å^{-1}$/pixel, which is 30% larger than the 0.0166 $Å^{-1}$/pixel assumed in the earlier analysis, where the explained fraction stays at the random baseline (Fig. S3 D; Table S9). This fitted pixel size agrees with the shortest camera length recorded in the acquisition notes. Because elliptical distortion cannot be fitted reliably on row-dominated patterns (the affine refinement fails to converge), we keep an isotropic calibration.

On this sparse frame, the explained peak fraction alone cannot distinguish between indexing codes: the dense theoretical reflection set of $Sb_2Se_3$ allows a matcher to place reflections onto amorphous speckle, so `scatterem` explains slightly more peaks on amorphous positions than on crystalline ones. We therefore compare spatial self-consistency, defined as the fraction of adjacent scan positions whose orientations agree within $3^\circ$, measured separately on crystalline and amorphous regions (Fig. S3 H; Table S9). On the binned frame, `scatterem` reaches much higher neighbor agreement on crystalline ribbons than on amorphous regions and places the beam closest to $[100]$ across most crystalline positions, matching the out-of-plane texture of the static film and resolving parts of the ribbons as $[100]$ domains (Fig. S3 E; Table S9). When py4DSTEM uses `scatterem`'s parameters, it reaches slightly higher crystalline neighbor agreement but places fewer positions near $[100]$ (Fig. S3 F), while pyxem on the dense patterns achieves lower crystalline agreement (Table S9). With its original settings, py4DSTEM produces spatially incoherent maps at both calibrations, and almost no positions lie near $[100]$; the nearly uniform colors in Fig. S3 G mask orientation jumps larger than $3^\circ$ between neighboring pixels (Table S9).

Neighbor agreement also depends on how the radial shells are constructed. The uniform 0.01 $Å^{-1}$ grid used for this phase in the main text gives full weight to reflections above about 1 $Å^{-1}$, whereas clustering shells at 0.002 $Å^{-1}$ merges those outer reflections into a few wide shells. Both clustered shells and a uniform grid cut off at 1 $Å^{-1}$ raise crystalline neighbor agreement on the experimental frame (Table S9). On the simulated stand-in below, where ground truth is known, the full uniform grid is more accurate within $2^\circ$ (89% against 45% for clustered shells), so we keep the uniform grid for the maps here. Even with the best settings, most crystalline neighbor pairs still disagree across all tested codes, showing that the sparse, unprecessed acquisition itself limits orientation mapping on this frame.

### S3.1 Denoising and disk detection on a simulated frame

Because spatial self-consistency alone cannot separate genuine orientation improvements from smoothing artifacts without ground truth, we simulated a stand-in frame with known crystal orientations. We embedded $[100]$-textured, slightly bent $Sb_2Se_3$ ribbons inside an amorphous film across $128 \times 128$ probe positions, calculated kinematic diffraction patterns without precession, and rendered them onto the measured amorphous background with Poisson shot noise using the fitted detector calibration. The Bragg intensities were scaled so that matched-filter detection recovers the same median peak count per crystalline pattern as on the experimental frame (Table S1). Using the same detection and indexing parameters in `scatterem`, we then compared four ways of preparing the input (Table S1): $4 \times 4$ spatial binning, a four-dimensional Wiener filter, a hash-grid implicit neural representation (INR), and the pretrained FCU-Net disk detector in place of template matching. Only $4 \times 4$ binning improves orientation accuracy, raising the share of crystalline positions indexed within $2^\circ$ from 89% to nearly 100% while leaving amorphous positions unindexed (Table S1). Wiener filtering leaves crystalline accuracy unchanged but assigns orientations to amorphous regions. The INR retains only 77% of the scattered counts and attenuates weak Bragg disks, lowering orientation accuracy. FCU-Net mistakes amorphous speckle for Bragg disks: under its default thresholds it indexes nearly all amorphous positions, and no probability cut, even one chosen using ground truth, matches template matching (Table S1). When diffraction patterns contain only a few strong reflections, denoising priors tend to erase the weak disks needed for indexing, whereas spatial binning accumulates Bragg counts by trading off spatial resolution. Because simulated kinematic Bragg intensities are more uniform across reflections than the measured unprecessed intensities, the experimental frame is even more difficult to index.

## S4 Datasets and processing parameters

The experimental and processing settings for all simulated and measured datasets are compiled in three tables: Table S2 lists the specimens and acquisition conditions, Table S3 gives the reciprocal-space calibrations and peak-detection settings, and Table S4 gives the orientation plans and matching parameters. A dash marks a parameter that is not stated in the original dataset records. In addition, Table S5 collects supplementary metrics discussed in the main text, Section S2, and Section S5, while Table S7 lists the orientation-plan zone-axis counts for all eleven Laue groups.

## S5 AuAgPd: a multi-grain nanowire

We tested orientation matching across the full cubic $m\overline{3}m$ fundamental domain on the multi-grain AuAgPd nanowire dataset from the py4DSTEM benchmark (Ophus et al., 2022), where several grains overlap through the wire thickness. Before comparing `scatterem` and py4DSTEM directly, we resolved four calibration and convention issues. First, the elliptical distortion fit used in the standard py4DSTEM tutorial diverges on this dataset because a beamstop shadows an angular sector of every diffraction ring, shifting the calibrated pixel size by 8.9% away from the true spacing (Table S3); the calibration check of Section 2.8 catches such errors. Second, the beamstop also shifts the pattern center ($\boldsymbol{q} = 0$) measured by the tutorial procedure by 3 pixels (0.063 $\text{Å}^{-1}$). We instead determine the center from the common midpoint of Friedel pairs $\pm\boldsymbol{g}$ in the peak list and fit a plane across the scan; this center agrees within 0.2 pixels with the vacuum-probe center and across all four scan quadrants (Table S3). Third, the frame-convention check of Section 2.9 shows that py4DSTEM’s stored orientation matrices must be transposed to represent crystal-to-laboratory rotations: after transposition, predicted reflections fall near measured peaks almost as often as in `scatterem`, whereas untransposed matrices perform barely above random rotations (Table S5). Fourth, because multiple grains overlap along the beam, comparing only the single best match per pattern is ambiguous, so we check whether any of the top four orientations from one code matches any of the top four from the other.

Using the default kernel width $\delta$ (Table S4), `scatterem` and py4DSTEM agree within $2^\circ$ on at least one of the top four orientations at 59.4% of high-confidence scan positions, compared with 42.9% when comparing only the single best match (Fig. S4; full agreement metrics in Table S5). Refining each candidate orientation independently with Eq. (7) at the same kernel width leaves this agreement nearly unchanged, whereas joint point-process refinement via Eq. (9) lowers agreement with py4DSTEM even though it explains a larger share of the measured peaks than Eq. (7) with the same four orientations (Table S5). In the joint model, only about a quarter of the measured peaks are assigned to the crystal components on AuAgPd, similar to CuTd and well below the 80% seen on the thin Au film (Table S5); we use this share to gauge whether the joint model describes a dataset well. On peaks held out from the fit, none of the refinement methods predicts much more than random orientations (Table S5). The AuAgPd peak lists therefore constrain each orientation only weakly, so agreement with py4DSTEM cannot rank the refiners on this dataset (Section 4). Among the matching parameters, inter-code agreement is most sensitive to the radial kernel width $\delta$: narrowing $\delta$ to 0.03 $\text{Å}^{-1}$ or to half the smallest shell gap drops agreement sharply, and running Eq. (7) with a different $\delta$ than the coarse match reduces agreement by more than 40% (Table S5). Coarse matching and refinement should therefore use the same kernel width.

Because agreement between two codes does not prove physical accuracy, we also checked how well the indexed orientations explain the measured peak lists (Table S5). With four orientations per pattern, `scatterem` explains 39.8% of the measured Bragg peaks, compared with 21.9% for py4DSTEM; restricting `scatterem` to one or two orientations explains correspondingly fewer peaks (Fig. S4 E; Table S5). At the diagnostic excitation-error cutoff, predicted-reflection recall is well above random orientations and drops monotonically as the cutoff widens (Table S5). Even so, nearly half of the predicted reflections have no measured counterpart on shells where other peaks are detected, and about one third fall on shells with no detected peaks in that pattern (Table S5), because the kinematic model over-predicts weak reflections in this thick nanowire. Although the strongest rings lie near their theoretical fcc radii, 9 of the 13 rings are wider than the check window, so the single-ring check is inconclusive (Table S3). A ring-radius check also misses a center offset, which broadens every ring evenly; we detected that offset only through the Friedel-pair center fit described above.

Optimizing $\delta$, $\sigma_s$, and $\omega$ jointly on the three-dimensional grid of Section 2.7 raises the explained peak fraction from 51.5% (the best $\delta$ at default $\sigma_s$ and $\omega$) to 58.6% by widening $\sigma_s$ and increasing $\omega$ (Table S4; Table S5). At that wider excitation-error envelope, keeping the default $\delta$ lowers the explained fraction (Table S5), showing that the three parameters are coupled and need a joint search. Applying the AuAgPd-optimal $\sigma_s$ and $\omega$ to the $WS_2$ dataset at its own best $\delta$ changes the explained fraction by only 1.2 percentage points (Table S5): the excitation parameters transfer well between these two acquisitions, whereas $\delta$ remains specific to each dataset (Section 2.7). On one NVIDIA H200 GPU, `scatterem` indexes all 8,866 patterns of the nanowire with four matches per pattern at 51,700 patterns/s once the plan is built, or 33,900 patterns/s including plan construction (Table S4; Table S5).

## S6 Additional algorithmic and implementation details

### S6.1 Orientation plan, harmonic encoding, and deterministic matching

To construct the symmetry-reduced zone-axis grid of Section 2.3, we specify the crystal's Laue group by the generators of its proper rotation subgroup (for example, a four-fold rotation about $[001]$ and a three-fold rotation about $[111]$ for the cubic group $m\overline{3}m$) and close the group numerically (Grosse-Kunstleve, 1999). We sample the unit sphere quasi-uniformly at the requested angular step using eight octant grids interpolated by spherical linear interpolation. To restrict the grid to one fundamental sector (Nolze & Hielscher, 2016) under Friedel symmetry (which equates any zone axis to its antipode), we retain a candidate direction only if it has the largest Cartesian coordinates $(z, x, y)$ in lexicographic order among all members of its orbit under the proper Laue operators and their negatives. The lexicographic rule is an arbitrary choice; any deterministic orbit representative defines a valid fundamental sector. A final filtering pass removes near-duplicate directions along sector boundaries where the non-symmetry-adapted spherical grid oversamples seams. Unlike reciprocal-space asymmetric units tabulated in reference settings and transformed to the target cell (Grosse-Kunstleve et al., 2002), this operator-based construction requires no predefined wedge and handles all eleven Laue groups in any Cartesian unit-cell setting (Table S7).

For fast forward evaluation of pattern harmonics (Eq. (5)) on CUDA GPUs when gradients are not required, a fused NVIDIA Warp kernel assigns one thread to each peak-shell pair and accumulates Eq. (5) over harmonic order $k$ using a complex rotation recurrence with atomic additions. This avoids materializing the intermediate $(P, K)$ array for $P$ total peaks; the native PyTorch implementation serves as the differentiable reference path.

When discrete Bragg peak detection is unreliable at very low electron dose, dense diffraction patterns can be passed directly into the same correlator. We bilinearly sample the compressed intensity $I^\omega$ across $n_\gamma$ azimuths and nine radial points spanning $\pm 2\delta$ around each shell radius $q_\ell$, weight the radial samples by the square-root Gaussian kernel of Eq. (5), apply a one-dimensional real FFT along the azimuth, and multiply by the azimuthal envelope $E_{\ell k}$ to match the normalization and phase convention of Eq. (5).

To guarantee deterministic indexing across GPU hardware and streaming chunk sizes, near-ties in the correlation score of Eq. (6) (defined as candidates within $32\varepsilon_{\text{float32}}$ of the maximum score, where $\varepsilon_{\text{float32}}$ is single-precision machine epsilon) are broken in favor of the lowest zone index, lowest phase index, unmirrored branch, and lowest azimuthal bin. Because different zone-axis chunk sizes accumulate floating-point sums in slightly different orders that can differ by a few units in the last place (ulps), this rule ensures that the returned orientations do not depend on the chunk size. For multi-phase datasets, per-pattern phase fractions can additionally be estimated by an exhaustive non-negative least-squares fit of the best-matched template of each candidate phase to the measured peak intensities.

Each stage of the module (orientation-plan construction, sparse harmonic matching, dense ring matching, single-orientation gradient refinement, joint point-process refinement, and phase-fraction decomposition) is exposed through `scatterem`'s reconstruction runner, which records execution provenance (including hyperparameter configuration, input hashes, and compute device) alongside the output arrays. Indexed maps can also be exported as three-dimensional voxelized lattice fields for crystallographic tomography.

### S6.2 Orientation refinement optimization schedules

In single-orientation gradient refinement via Eq. (7), the precession-averaged excitation envelope $\bar{e}_{\boldsymbol{g}}(R)$ is evaluated in log-mean-exp form so that its gradient remains finite when individual tilt exponentials underflow. The smooth excitation gate uses a transition width $w_\chi = 2 \times 10^{-3}$ $\text{Å}^{-1}$, with $|s_{\boldsymbol{g}}|$ taken as the minimum excitation error over the precession ring. Each orientation is parameterized as a tangent rotation vector $\boldsymbol{w}$ about its coarse match, $R = \exp([\boldsymbol{w}]_\times) R_{\text{seed}}$, so that both out-of-plane tilts and the in-plane rotation share the same radian unit and the adaptive per-coordinate step of Adam (Kingma & Ba, 2015) balances the weaker tilt gradients against the stronger in-plane gradient. By default, we run 200 Adam steps with an initial step size of $5 \times 10^{-3}$ rad decayed to zero on a cosine schedule. Because the total objective is a separable sum over patterns, batched optimization is mathematically identical to independent per-pattern refinement.

For joint point-process refinement via Eq. (9), we initialize the global hyperparameters once per dataset by maximizing Eq. (9) over a 512-pattern subset held at their coarse orientations, fitting the detection threshold $y_{\min}$, the log-intensity scale $\sigma_I \leq 1$, and a scan-level excitation-error width. These global parameters are then fixed. The positional uncertainty $\sigma_q$ is set to the measured radial scatter of Bragg peaks around the crystal shells (Section 2.7), capped at half of the smallest gap between adjacent shells. During per-pattern refinement, we optimize each grain's tangent rotation vector about its coarse match, the per-grain intensity scale $a_j$, the per-grain excitation-error width $\sigma_{s,j}$ (bounded within a factor of three of the scan-level width), and the background density $\beta$. Optimization starts with 50 Adam warmup iterations updating only $a_j$ and $\beta$, followed by 400 iterations of joint optimization over all per-pattern parameters at learning rate $10^{-3}$. To widen the basin of convergence, $\sigma_q$ and $\sigma_I$ start at $\max(\sigma_q, \delta)$ and $\max(\sigma_I, 0.5)$ and anneal linearly to their fitted values over the first 200 joint steps. For each pattern, we retain the iterate with the highest log-likelihood so that refinement never degrades the objective relative to the coarse seed.

### S6.3 Parameter tolerances, simulation setup, and throughput breakdown

Across our experimental benchmarks, the optimal radial kernel width $\delta$ selected by the parameter search of Section 2.7 varies widely relative to the measured peak scatter: it equals 2.0 times the measured radial scatter on the AuAgPd nanowire (Section S5), but 10 to 20 times the radial scatter on the $WS_2$ thin film, depending on the peak extraction. Setting $\delta$ to half the smallest shell gap falls below the experimental peak scatter on AuAgPd because crystals with many shells contain nearly degenerate shell pairs. In the automated plan-parameter search, the fixed geometric evaluation tolerance $\tau$ is set to three times the normalized median absolute deviation (NMAD) of the measured peak radii around their nearest crystal shell, which also serves as a lower bound for $\delta$. This $3 \times$ NMAD tolerance is used for the parameter search on every dataset and for the Au film explained fractions in Section 3.5; the code comparisons on AuAgPd (Section S5, including its grid search) and CuTd (Section S2) use a stricter tolerance of $2 \times$ NMAD.

In the multi-grain simulation benchmark (Section 2.10), peaks are extracted once from the simulated dense patterns by subtracting each pattern's radial median profile (the median pixel intensity at each integer radius) to remove the central disk and diffuse background without biasing inner Bragg peak centroids, then applying a matched filter with both a fixed count threshold and a local Poisson-noise multiple (Table S3). Against the ground-truth simulated reflections above the noise floor, this detector achieves 98.0% precision and 87.6% recall on the dynamical Bloch-wave patterns (97.6% precision and 87.0% recall on the kinematic patterns). Although the simulated reciprocal pixel size is exact by construction, we run the automated calibration check of Section 2.8 identically to the experimental runs. For external comparisons, py4DSTEM (version 0.14.18) is run on the identical peak lists in two configurations (first with `scatterem`'s selected $(\delta, \sigma_s, \omega)$ on a $1°$ grid, and second with its native defaults on its $2°$ grid), returning five matches per pattern in both cases. Similarly, pyxem (version 0.21.0) runs on the centered dense patterns with a $1°$ grid, returning its top five matches. On the $L = 1$ dataset, the physical peak-support convention test of Section 2.9 identifies the exact coordinate transformation for each external code and coincides with the transformation minimizing ground-truth misorientation.

Experimental matching throughputs reported in Section 3 (spanning roughly $2 \times 10^2$ to $10^5$ patterns/s) are lower than the synthetic H200 single-match benchmark ($2.4 \times 10^5$ patterns/s at $2°$ and $6.7 \times 10^4$ patterns/s at $1°$ Section 2.11) for three reasons: (1) the experimental datasets involve larger radial shell counts (43 shells for $WS_2$, 131 shells for $Sb_2Se_3$), extract multiple orientations per pattern, or use larger lower-symmetry plans (the orthorhombic $Sb_2Se_3$ plan contains 4,186 zone axes at $1°$ and 65,341 at $0.25°$); (2) the Au film, NiAl–Cr(Mo), and CuTd runs used an NVIDIA RTX A6000 workstation GPU rather than an H200; and (3) several experimental timings include orientation-plan construction and first-call overhead, which dominate on the smaller 7,273-pattern CuTd frame (Table S6).

## S7 Extended experimental details and diagnostics

### S7.1 $WS_2$: mirror-branch symmetry and historical refinement objective

To check the exactness of in-plane angle recovery on 2H-$WS_2$, we generated 24 noise-free synthetic $[0001]$ diffraction patterns at known in-plane rotation angles $\theta$ (Table S5). While `scatterem` recovers every input angle $\theta$ exactly, py4DSTEM returns $-\theta$ for most test angles because a $[0001]$ 2H-$WS_2$ pattern has $6mm$ plane symmetry, creating two degenerate maxima in the azimuthal correlation. On the experimental scan, py4DSTEM accordingly selects the mirrored branch at roughly half of the scan positions (Table S5), which our comparison routine resolves per pattern, whereas `scatterem`'s deterministic tie-breaking selects one consistent branch.

For out-of-plane mistilt on thin $WS_2$ flakes with broadened excitation envelopes ($\sigma_s = 0.08$–$0.15$ Å$^{-1}$ Table S4), the refined tilt depends on whether the refinement objective includes the excitation gate of Eq. (7). The gated objective keeps refined orientations near the coarse zone axis (median $13.8°$), whereas the ungated objective of earlier versions of `scatterem` moves orientations all the way to $[0001]$ (median $0.0$–$0.25°$) when run for 200 Adam steps (Table S5).

### S7.2 $Sb_2Se_3$: calibration, shell clustering, whole-scan metrics, and refinement tests

Because the large textured grains in the $Sb_2Se_3$ film (Section 3.4) do not form clean powder rings, we calibrate reciprocal sampling directly from indexed patterns by fitting a $2 \times 2$ affine map between measured detector offsets and predicted reflections of the best matches, iterated to convergence over 2,000 patterns. This yields $\Delta k = 0.016982$ Å$^{-1}$/pixel with 0.66% ellipticity on both scans and a bootstrap uncertainty of 0.003% in $\Delta k$, sufficient to resolve the 1.2% difference between $a = 11.79$ Å and $c = 11.65$ Å. The two calibrations recorded with the dataset (0.0166 Å$^{-1}$/pixel from an earlier analysis and 0.0163 Å$^{-1}$/pixel from the acquisition header) are 2.3% and 4.1% too small. On the calibration subsample, matching explains 17.3% of measured peaks at the earlier calibration compared with 39.1% at the fitted value.

For this large orthorhombic cell, the default shell-clustering procedure of Section 2.3 fails: below 1.6 $Å^{-1}$, $Sb_2Se_3$ has over a thousand distinct reflection radii $|\boldsymbol{g}|$, almost all separated by less than the default 0.01 $Å^{-1}$ merging tolerance. Single-linkage clustering therefore chains reflections into only 14 wide shells (the widest spanning 0.95 $Å^{-1}$), dropping the explained peak fraction to 27.8%. Tightening the clustering tolerance to 0.002 $Å^{-1}$ (151 shells) or switching to a uniform 0.01 $Å^{-1}$ radial grid (131 shells) restores the explained fraction to 44.5% and 44.7%, respectively. The parameter search of Section 2.7 also requires this explicit radial grid and a fixed scoring tolerance because the scatter of measured radii around their nearest theoretical radius is uninformative when theoretical radii are densely packed.

Across the full $320 \times 320$ scan, the mean explained peak fraction falls from 0.66 in the central 3 µm subregion to 0.17 in the bottom ten grid rows, consistent with imperfect descan alignment at the scan edges under 20 kHz precession. On the central 3 µm subregion (10,000 stride-2 grid positions), py4DSTEM explains 22.9% of peaks with the settings of an earlier analysis and 5.4% with its native defaults, rising to 59.2% when supplied with `scatterem`'s selected $(\delta, \sigma_s, \omega)$ (compared with 66.3% for `scatterem` and 28.6% for pyxem). With the earlier settings, py4DSTEM assigns large regions to a $[010]$ zone axis (putting the 3.99 Å axis out of plane), whereas `scatterem` places the beam closest to $[100]$ in 42 of 44 grains, matching the texture reported for atomic-layer-deposited $Sb_2S_3$ (Wu et al., 2025). On the whole scan including the degraded edges, the ranking is unchanged: explained fractions are 46.4% (`scatterem`), 40.3% (matched py4DSTEM), and 20.4% (pyxem), and repeat-scan agreement within 1° is 78%, 61%, and 50%, respectively.

Testing continuous refinement on the central subregion shows that single-orientation refinement via Eq. (7) repeats with a median scan-to-scan misorientation of 0.10° (0.14° with the normalizer frozen at the coarse seed) and maintains the coarse explained fraction. Joint point-process refinement via Eq. (9) on three coarse matches per pattern raises the scan-to-scan median difference to 0.88° (predominantly out-of-plane tilt, median 0.67° where both scans are well explained) and lowers the explained fraction to 57.5%. Its global hyperparameter fit pushes $\sigma_q$ to its lower bound of 0.001 $Å^{-1}$, with excitation width 0.002–0.007 $Å^{-1}$ and log-intensity scale $\sigma_I =$ 0.76–0.97 across the two scans (Table S5). An alternative joint mixture refinement that fits raw intensities without a detection model repeats no better (median 1.30°) and explains still fewer peaks (46.5%). On one NVIDIA H200 GPU (matching stage only), the 1° plan (4,186 zones) runs at 2374 patterns/s and the 0.25° plan (65,341 zones) at 181 patterns/s.

### S7.3 Au film (SEM): sparse streaming, calibration, and spatial pooling details

For the 30 kV Au film scan recorded with the ASI FeliS (Timepix3) detector (Section 3.5), ASI Luna converts electron events into the raw compressed sparse row (CSR) format of LiberTEM (Clausen et al., 2026), occupying roughly one fifth the disk space of an equivalent dense 8-bit array (Table S5). By memory-mapping these CSR files and densifying small batches on demand, we compute virtual bright-field images, position-averaged diffraction patterns, and matched-filter peak lists in a streaming pass without loading a dense 4D array into memory, reusing the reader we developed for sparse 4D Camera event data. This reader is not part of `scatterem` 0.6.0; LiberTEM reads the format, and the reproduction notebooks read it with a small NumPy reader.

Fitting the reciprocal-space pixel size to four fcc Au rings places every ring within 0.5% of its theoretical radius (Table S3), whereas a geometric calibration derived from the bright-field disk radius and the nominal convergence semi-angle is 5.3% larger (Table S3). As on CuTd (Section S2), the automated single-ring check (Section 2.8) places the $\{111\}$ ring at negligible error but flags the check as inconclusive because the ring width exceeds the target calibration tolerance. Spurious inner peaks detected inside the $\{111\}$ shell do not match any fcc Au spacing and are filtered before indexing (Table S3).

In the split-half validation test of Section 3.5, we compare three spatial pooling methods evaluated on the held-out lower scan rows (at test positions with at least three detected half-B peaks; Table S5) after tuning free parameters on the upper rows:

1. **NLSTEM** (Yang et al., 2026), a non-local 4D-STEM denoising method inspired by NLPAR in EBSD (Brewick et al., 2019), averages each pattern with neighbors in a $5 \times 5$ spatial window whose principal-component features are statistically indistinguishable under a chi-square test. We execute NLSTEM directly on the sparse CSR events on the GPU (Table S5).
2. **Non-local harmonic averaging** operates directly on the normalized harmonic coefficients $X_i$ of Eq. (5), computing a weighted average over the same $5 \times 5$ spatial neighborhood with weights $\exp\left(-\left(1 - s_{ij}\right)/h\right)$, where $s_{ij}$ is the real two-sided spectral inner product between patterns $i$ and $j$. Neighbors with similar orientations receive weights near unity, while neighbors across a grain boundary are exponentially suppressed; the bandwidth $h$ and relaxed peak-detection threshold are selected on the tuning rows (Table S3; Table S4).
3. **Candidate Markov random field (MRF)** retains several top candidate orientations per pattern independently and chooses one orientation per pixel by minimizing the negative correlation plus a truncated linear misorientation penalty, $\beta \min(\Delta\theta/5°, 1)$, across the four nearest spatial neighbors using iterated conditional modes, with $\beta$ selected on the tuning rows (Table S4).

### S7.4 NiAl–Cr(Mo): specimen preparation and MAPED preprocessing

The eutectic NiAl–Cr(Mo) in situ composite of Section 3.6, with nominal composition $Ni_{30.6}Al_{36}Cr_{31.4}Mo_2$ (Titz et al., 2024), was produced by directional solidification at a growth rate of 1 mm/min. Cylindrical creep specimens (4.5 mm high, 3 mm diameter) were machined from the cast rod by electrical discharge machining with their axes perpendicular to the growth direction. One specimen was crept at 750 °C under 250 MPa applied stress to 5% creep strain and cooled under load. A TEM lamella was lifted out from the specimen center in a Zeiss Crossbeam 540 focused ion beam instrument, with the lamella plane parallel to the stress axis and perpendicular to the growth direction, thinned stepwise from 30 to 5 kV, and polished at 2 kV.

To record the multi-angle precession electron diffraction (MAPED) dataset (Ribet et al., 2025), five $1024 \times 1024$ scans were acquired at a 6.01 nm step without hardware precession or an energy filter: one with the beam on the optic axis and four tilted by about 9 mrad along $\pm x$ and $\pm y$ (Table S2). Each beam tilt shifts the probe on the specimen by 7 to 14 scan steps; we register each tilted scan to the untilted scan via phase correlation of their virtual annular dark-field images. A smooth fit to the residual descan of each scan (spanning about 10 by 19 pixels across the field) locates the direct beam in every pattern, after which patterns are shifted to a common center and summed across the five tilts. A position-dependent ring calibration (fitting the $\{110\}$ radius, ellipticity, and a radial distortion term per $16 \times 16$ block of scan positions and smoothing with a spline; Table S3) places the $\{110\}$, $\{211\}$, and $\{220\}$ disks within 0.4, 1.0, and 0.6% of their B2 NiAl radii at 90% of positions.

## S8 Extended diagnostics of matching and refinement limitations

### S8.1 Friedel 180° ambiguity diagnostics

On kinematic fcc Au test patterns of 20 Å foil thickness, the coarse harmonic match selects the wrong 180° Friedel-related branch in 19 of 300 random orientations. On dynamical Bloch-wave patterns of 5–60 nm Au, the wrong branch is chosen in 6.3% of unprecessed patterns (with no trend in thickness), dropping to 2.5% under 1° precession. Although an oracle Bloch-wave intensity fit evaluated at the true orientation selects the correct branch in 2,243 of 2,250 patterns (Table S5), the wrong branch returned by the matcher is tilted 2–4° away from the exact partner (median 3.0°) so that its Laue circle mimics the measured intensity asymmetry. Consequently,

Bloch-wave re-scoring of both refined branches with a local search over tilt and thickness corrects only one third of branch errors (20 of 60) in 10–60 nm foils without precession while breaking 27 of 1,110 previously correct matches (Table S5).

### S8.2 Single-orientation gradient refinement drift

To isolate the normalization bias of Eq. (7), we initialized gradient ascent at the exact ground-truth orientation on 256 noise-free single-grain fcc Au patterns (50 Å foil thickness, near zone axes). Without the excitation gate, optimization drifts away from the ground truth by a median of $0.76°$ (maximum $6.7°$ Table S5) while raising the correlation score above the ground-truth value in all 256 patterns, because the template norm in the denominator decreases more than the numerator (median $-2.6\%$ versus $-0.06\%$). Because this bias scales with the relrod length $\sigma_s$, preliminary tests on thinner 20 Å foils did not expose it. Adding the excitation gate of Eq. (7) leaves the noise-free drift essentially unchanged (median $0.79°$, maximum $6.8°$), but on detected single-grain peak lists (10 nm Au, three seeds), the gated objective preserves the coarse recovery rate within 0.4 percentage points, whereas removing the gate causes 14 to 28 percentage points of Bloch-wave grains to drift beyond $2°$ (Table S5). For multi-grain columns ($L \geq 2$), Eq. (7) still suffers from cross-talk and incomplete per-grain peak lists, reducing recovery at every $L \geq 2$. Switching to the unnormalized joint point-process likelihood of Eq. (9) eliminates most of this recall loss while reducing median angular error below the coarse match at all $L$: by more than a factor of two for $L \leq 2$, from $0.94°$ to $0.58°$ at $L = 3$ on the Bloch-wave data, and with smaller gains at $L = 4$ and 5 (Table S5).

### S8.3 Kinematic intensity limits in joint point-process refinement

In the four multi-grain Bloch-wave simulation runs ($L = 4, 5$) where joint point-process refinement loses the largest fraction of coarse matches (6–9% relative loss), the global hyperparameter fit drove the log-intensity scale $\sigma_I$ near its upper bound (0.98) while collapsing the scan-level excitation-error width to the narrowest values among all 60 runs (0.0021–0.0029 $Å^{-1}$ Table S5); fixing the width to a typical physical value restores only part of the lost recall. Replacing kinematic intensities with precomputed precession-averaged Bloch-wave lookup tables restores single-grain recovery and lowers the median orientation error to 0.14–$0.19°$ across three random seeds, at the cost of roughly 2 h on 48 CPU cores to build each lookup table (Table S5). Two secondary model approximations also contribute: because the scan-level excitation-error width is fitted at coarse orientations lying 1–$1.5°$ from the truth, the fitted envelope is two to six times wider than the physical relrod width (acting as a beneficial annealing schedule, though jointly annealing toward a refitted narrower width remains an open improvement); and on noise-free single-grain patterns simulated with exact $\text{sinc}^2$ relrods, approximating the relrod profile by a Gaussian envelope introduces a residual median drift of $0.06°$ (maximum $0.39°$ Table S5).

Across the four experimental datasets tested with Eq. (9) (AuAgPd, CuTd, 30 kV Au SEM, and $Sb_2Se_3$), the fitted global hyperparameters consistently hit boundary constraints: $\sigma_q$ hits its upper cap (half the smallest shell gap) on AuAgPd, CuTd, and Au SEM and its lower bound (0.001 $Å^{-1}$) on $Sb_2Se_3$, while $\sigma_I$ approaches its upper bound of 1.0 on AuAgPd (0.97), CuTd (0.92), and one $Sb_2Se_3$ scan (0.97; Table S5), showing that kinematic intensities carry little predictive information in these thick or dynamically scattering specimens.

The joint likelihood is also sensitive to systematic peak-position errors. On an earlier AuAgPd peak list whose origin was shifted by 0.063 $Å^{-1}$ (Section S5), Eq. (9) assigned only 11% of measured peaks to the crystal components, leaving the likelihood nearly flat in orientation and causing severe drift away from the coarse match. Correcting the pattern origin raises this crystal-assigned share to 25% (Table S5), after which Eq. (9) explains more peaks than Eq. (7) (41.5% versus 36.8%) while still lowering any-of-four agreement with py4DSTEM from 59.4% to 42.6% (Section S5). Because held-out peaks on AuAgPd are predicted barely above random chance by every method (Table S5), this lower inter-code agreement reflects the weak orientational constraint of the AuAgPd peak lists rather than a confirmed accuracy loss: on the ground-truth simulations, the change in explained fraction between Eq. (9) and Eq. (7) tracks the change in true accuracy ($r = 0.78$) much more closely than inter-code agreement with py4DSTEM does ($r = 0.43$).

**Table S1.** Preprocessing and Bragg-disk detection on the simulated stand-in for the in situ frame (Section S3.1), all indexed in `scatterem` with the same parameters. *Peaks*: median detected peaks per crystalline pattern; $\leq 2°$, $\leq 5°$: percentage of crystalline positions whose misorientation to the ground truth (Laue group $mmm$) is within that angle (rounded to the nearest percent); *Amorph.*: percentage of amorphous positions assigned an orientation. The Wiener regularization strength and INR hash-table size were selected on held-out counts; the INR retains 77% of the total scattered counts. [a]Default module thresholds; [b]probability cut from the Poisson noise control; [c]best cut chosen with the ground truth.

| Input / detector | Peaks | $\leq 2°$ | $\leq 5°$ | Amorph. |
| --- | --- | --- | --- | --- |
| Raw, template | 14 | 89% | 89% | 0% |
| 4 × 4 binned | 16 | 100% | 100% | 0% |
| Wiener ($\alpha = 8$) | 14 | 89% | 89% | 10% |
| INR ($2^{20}$ entries) | 8 | 64% | 68% | 2% |
| FCU-Net[a] | 9 | 76% | 80% | 100% |
| FCU-Net[b] | 6 | 44% | 60% | 0% |
| FCU-Net[c] | 7 | 73% | 77% | 0% |

**Table S2.** Datasets and acquisition parameters. [a]The bicrystals of Section S1 use the same simulation with a single 10 nm layer. [b]Recorded and matched without precession.

| Dataset | Specimen and phase | Acquisition | Scan | Detector |
| --- | --- | --- | --- | --- |
| Simulation[a] | fcc Au, $a = 4.08$ Å; $L = 1$–5 layers, each a Voronoi tessellation of 12 grains; 10 nm per layer, or 30 nm in total | Kinematic and Bloch-wave forward models; 200 kV; 1° precession, 12 tilts | $64 \times 64$, 10 Å step; 3 seeds per case | $128 \times 128$ pixels, $\Delta k = 1/32$ $Å^{-1}$/pixel, disk radius 3 pixels; $10^5$ electrons per pattern |
| Throughput test | Synthetic fcc Au and fcc Cu | — | 65,536 patterns | — |
| $WS_2$ | 2H-$WS_2$, $P6_3/mmc$, $a = 3.18$ Å, $c = 12.5$ Å; polycrystalline film, [0001] fiber texture | py4DSTEM tutorial data; no precession[b] | $128 \times 128$ | $128 \times 128$ pixels |
| AuAgPd | AuAgPd alloy, fcc, $a = 4.08$ Å; multi-grain nanowire | py4DSTEM ACOM benchmark data (Ophus et al., 2022); no precession[b] | $62 \times 143$ (8,866 patterns) | — |
| CuTd (Section S2) | Cu, fcc, $a = 3.6149$ Å; multiply twinned nanotetrahedron | 200 kV; no precession[b] | $256 \times 256$, 10.84 Å step | DECTRIS ARINA, $192 \times 192$ pixels |
| Au film (SEM) | Au, fcc; 10 nm polycrystalline film on a SiN membrane | Zeiss Gemini SEM in transmission, 30 kV, 17 pA; no precession | $400 \times 400$, 1.004 nm step | ASI FeliS (Timepix3), event-driven, $512 \times 512$ pixels; converted to the raw CSR format of LiberTEM (Clausen et al., 2026) by ASI Luna after acquisition; mean 7,056 counts per pattern |
| NiAl–Cr(Mo) | B2 NiAl, $a = 2.887$ Å, and bcc Cr(Mo) lamellae; deformed in situ composite; matched as B2 NiAl | 200 kV; convergence semi-angle 0.94 mrad; no precession, no energy filter; descan on; 65 µs dwell; five scans, beam on axis and tilted by about 9 mrad along $\pm x$ and $\pm y$, summed after registration and descan correction | $1024 \times 1024$ per scan, 6.01 nm step; common field $1004 \times 1003$ | DECTRIS ARINA, $192 \times 192$ pixels |
| $Sb_2Se_3$ | $Pnma$, ICSD 30973, $a = 11.79$, $b = 3.99$, $c = 11.65$ Å; bent film | 200 kV; 0.7° precession; two scans 38 s apart, with | $320 \times 320$, 15 nm step | DECTRIS ARINA |

| Dataset | Specimen and phase | Acquisition | Scan | Detector |
| --- | --- | --- | --- | --- |
| | | and without a 20 eV energy filter | | |
| $Sb_2Se_3$ in situ (Section S3) | Same phase; crystallization series at 157 °C | Energy-filtered nanobeam diffraction, no precession; 33 µs dwell | $512 \times 512$, 8.4 nm step | — |

**Table S3.** Reciprocal-space calibration and peak detection. *Calibration check*: the single-ring check of the main text (Calibration check); “inconclusive” means that the measured ring is broader than the calibration tolerance.

| Dataset | Reciprocal sampling | Calibration check | Peak detection | Peaks per pattern |
| --- | --- | --- | --- | --- |
| Simulation | $\Delta k = 1/32$ $Å^{-1}$/pixel, exact by construction | Run as on the experimental data | Radial-median subtraction; matched filter; above 50 counts and above five times the local Poisson noise | Median 10 ($L = 1$) to 22 ($L = 5$), Bloch-wave |
| Throughput test | — | — | Synthetic peak lists | Mean 12 |
| $WS_2$ | — | — | — | 582,173 peaks in 16,384 patterns (tilt, score, timing); 752,127 in a denser extraction (in-plane agreement) |
| AuAgPd | Origin: common midpoint of Friedel pairs in the peak list, plane fit over the scan, 0.2 pixels from the vacuum-probe center (the tutorial’s beamstop origin was 3 pixels, 0.063 $Å^{-1}$, off); spacing at which the $\{111\}$ ring lies within 0.6% of its theoretical radius; no elliptical fit (beamstop shadows every ring, shifting the pixel size by 8.9%) | Inconclusive: 9 of 13 rings wider than the check window | — | — |
| CuTd | $\Delta k = 0.01642 \pm 0.00029$ $Å^{-1}$/pixel, fit of five fcc Cu ring modes; 4.8% smaller than a single-ring $\{111\}$ calibration | $\{111\}$ shell at $-0.4$%; inconclusive, ring width 0.021 $Å^{-1}$ | High-pass matched filter, central beam masked, fixed threshold 100 counts | Median about 14 in the particle (2 with a threshold relative to the central beam) |
| Au film (SEM) | $\Delta k = 0.003876$ $Å^{-1}$/pixel, fit to the $\{111\}$, $\{200\}$, $\{220\}$ and $\{311\}$ shells; every ring within 0.5%; ellipticity about 0.3%. Geometric calibration from the bright-field disk and the nominal 2.43 mrad semi-angle: 5.3% larger (effective semi-angle 2.31 mrad) | $\{111\}$ shell at $+0.02$%; inconclusive, ring width 0.016 $Å^{-1}$ | Matched filter, threshold 18 counts (0.005 false peaks per pattern on a Poisson null model); peaks inside the $\{111\}$ shell (17% of detections) removed. Harmonic averaging: half-dose threshold at one false peak per pattern; full-dose map: 12.5 counts | Mean 7.6; 17.1 at 12.5 counts |
| NiAl–Cr(Mo) | About 0.0169 $Å^{-1}$/pixel; per $16 \times 16$ block of scan positions: $\{110\}$ radius (28.7 to 29.5 pixels), ellipticity and a radial distortion term from the $\{200\}$, $\{211\}$, $\{220\}$ and $\{310\}$ shells, | $\{110\}$ shell at $-0.001$%; inconclusive, ring width 0.007 $Å^{-1}$ | Smooth background subtracted (Gaussian, 6 pixels); matched filter, disk radius 4.6 pixels; six robust standard deviations above the frame’s correlation noise; 10 to 82 pixels from the beam; on the summed patterns | Median 12 (10th to 90th percentile 10 to 15) |

| Dataset | Reciprocal sampling | Calibration check | Peak detection | Peaks per pattern |
| --- | --- | --- | --- | --- |
| | smoothed by a spline. Beam position from a smooth fit of the residual descan of each scan (10 by 18 to 21 pixels over the scan); tilted scans registered to the untilted one by phase correlation of the virtual annular dark field (7 to 14 scan steps) | | | |
| $Sb_2Se_3$ | $\Delta k = 0.016982$ $Å^{-1}$/pixel (0.016983 on the repeat scan), affine fit to indexed patterns; ellipticity 0.66% | — | Matched filter on each pattern’s azimuthal background; noise-control threshold 70 counts (80 on the repeat scan) | Median 47 |
| $Sb_2Se_3$ in situ | $\Delta k = 0.0216$ $Å^{-1}$/pixel from the explained fraction; isotropic | — | Noise-control threshold 20 counts; 70 counts after 4 × 4 binning | Median 36 on crystalline positions after binning |

**Table S4.** Orientation plan and matching parameters. *Joint refinement*: the point-process refinement of the main text (Refinement). [a]Plan parameters of the 1° run.

| Dataset | Orientation plan | $\delta$, $\sigma_s$, $\omega$ | Matches and refinement |
| --- | --- | --- | --- |
| Simulation | $m\overline{3}m$, 1° step, 778 zones | Selected by the search on 512 patterns | Five per pattern; joint refinement; single-orientation refinement (Eq. (7)) for comparison |
| Throughput test | $m\overline{3}m$, 2° (203 zones) and 1° (778 zones); 13 shells (Au) or 11 (Cu); 181 harmonics | — | One per pattern; two in a second run |
| $WS_2$ | $6/mmm$, 2° step, 382 zones; 43 shells (37 for the in-plane agreement); 181 harmonics | $\delta = 0.03$ $Å^{-1}$ (in-plane agreement) and 0.08 $Å^{-1}$ (default; tilt, score, timing); $\sigma_s = 0.02$ $Å^{-1}$ (default), 0.08–0.15 $Å^{-1}$ tested | Single-orientation refinement, 40 Adam steps; joint refinement |
| AuAgPd | $m\overline{3}m$, 203 zones | $\delta = 0.08$ $Å^{-1}$ (default); joint search: $\delta = 0.03$ $Å^{-1}$, $\sigma_s$ from 0.02 to 0.08 $Å^{-1}$, $\omega$ from 0.25 to 0.75 | Four per pattern |
| CuTd | $m\overline{3}m$, 1° step, 778 zones (py4DSTEM: 1,596) | Selected by the search | Single-orientation refinement; joint refinement on two stored matches |
| Au film (SEM) | $m\overline{3}m$, 1° step, 778 zones | $\delta = 0.05$ $Å^{-1}$, $\sigma_s = 0.12$ $Å^{-1}$, $\omega = 0.75$; search on 3,000 patterns, four matches | Coarse map; single-orientation refinement; joint refinement on two stored matches. Harmonic averaging: $5 \times 5$ window, $h = 0.3$. MRF: eight candidates at least 5° apart, four neighbors, penalty $\beta \min(\Delta\theta/5°, 1)$, $\beta$ from 0 to 0.2 chosen on the tuning half, eight ICM sweeps |
| NiAl–Cr(Mo) | $m\overline{3}m$, 1° step, 778 zones | $\delta = 0.03$ $Å^{-1}$, $\sigma_s = 0.02$ $Å^{-1}$, $\omega = 0.25$; search on 3,000 patterns | Two per pattern; single-orientation refinement of the best match |
| $Sb_2Se_3$ | $mmm$, 0.25° (65,341 zones) and 1° (4,186 zones); radial shells on a uniform 0.01 $Å^{-1}$ grid | $\delta = 0.01$ $Å^{-1}$, $\sigma_s = 0.12$ $Å^{-1}$ (0.04 on the repeat scan), $\omega = 0.25$[a] | Coarse match; joint refinement of three matches |

**Table S5.** Further results for the main-text datasets and the CuTd and AuAgPd benchmarks (Section S2 and Section S5). *Joint refinement*: the point-process refinement of the main text (Refinement); Eq. (7): single-orientation refinement. *Agreement*: share of positions where `scatterem` and py4DSTEM orientations agree within 2°.

| Quantity | Value |
| --- | --- |
| **Simulation (Bloch-wave, 10 nm per layer, $n = L$, 2° unless stated)** | |
| pyxem, recovered fraction within 5°, $L = 1$ | 75.5 ± 10.9% |
| `scatterem` coarse, recovered fraction with all five matches, $L = 3$ | 74.2 ± 5.6% |
| Median detected peaks per pattern, $L = 3$: Bloch-wave; kinematic | 20; 16 |
| 30 nm foil, coarse recovered fraction: $L = 1$; $L = 2$ | 81.8 ± 8.2%; 90.0 ± 4.4% |
| 30 nm foil, $L = 4$, recovered fraction: joint refinement; coarse | 64.6 ± 2.8%; 67.4 ± 6.0% |
| Recovered fraction after single-orientation refinement: $L = 1$; $L = 2$ | 98.2 ± 2.7%; 79.1 ± 9.6% |
| Median misorientation error, $L = 1$: coarse; single-orientation refinement | 0.76°; 0.54° |
| Median misorientation error, $L = 3$: coarse; single-orientation refinement; joint refinement | 0.94°; 0.96°; 0.58° |
| Median misorientation error, coarse → joint refinement: $L = 2$; $L = 4$; $L = 5$ | 0.76 → 0.33°; 0.88 → 0.73°; 0.97 → 0.88° |
| Median misorientation error after joint refinement, kinematic: $L = 1$; $L = 3$ | 0.18°; 0.54° |
| Eq. (7) without the gate, started at the true orientation (50 Å Au, 256 patterns): drift, median; maximum | 0.76°; 6.7° |
| Same, change from true to refined orientation (median): numerator; normalization denominator | −0.06%; −2.6% |
| Same, with the gate: drift, median; maximum | 0.79°; 6.8° |
| Detected single-grain peak lists (10 nm, three seeds), recovered fraction within 2°, Bloch-wave: coarse; Eq. (7); Eq. (7) without the gate | 95.1–100%; 95.1–100%; 71.4–85.6% |
| Same, kinematic | 95.5–100%; 95.5–100%; 92.4–100% |
| Joint refinement, four runs with the largest recall drop: coarse matches lost; excitation-error width (narrowest of all 60 runs) | 6–9%; 0.0021–0.0029 $Å^{-1}$ |
| Bloch-wave intensity lookup table: compute time per data set | approximately 2 h on 48 CPU cores |
| Gaussian relrod in joint refinement, exact $\mathrm{sinc}^2$ patterns: drift, median; maximum | 0.06°; 0.39° |
| **Friedel ambiguity (Bloch-wave Au, 5–60 nm)** | |
| Bloch-wave fit of the peak intensities at the true orientation: correct branch | 2243 of 2250 patterns |
| Bloch-wave re-scoring of both refined branches, 10–60 nm, no precession: errors fixed; correct matches broken | 20 of 60; 27 of 1110 |
| Same, 1° precession: errors fixed | 2 of 17 |
| Wrong branch: tilt from the exact partner, median; 10th–90th percentile | 3.0°; 2.0–4.3° |
| **$WS_2$** | |
| Positions that pass both confidence thresholds (stride-4 subsample) | 705 |
| In-plane agreement within 1°; median angular residual | 88.1%; 0.24° |
| Noise-free synthetic $[0001]$ test patterns | 24 |
| Positions at which py4DSTEM selects the mirrored branch: all; where the branches differ by more than 2° | 54%; 51% |
| py4DSTEM mistilt from $[0001]$: median; 10th–90th percentile | 15.8°; 15.6–17.6° |

| Quantity | Value |
| --- | --- |
| `scatterem` median tilt, refined: $\sigma_s = 0.02$ Å$^{-1}$; $\sigma_s = 0.08$–$0.15$ Å$^{-1}$ (coarse zone 14.0°) | 3.0°; 13.7–13.8° |
| Same at $\sigma_s = 0.08$–$0.15$ Å$^{-1}$, ungated objective, 200 steps | 0.0–0.25° |
| Geometric (ellipse) mistilt: median; 10th–90th percentile | 10.1°; 5.7–16.7° |
| Gradient refinement (Eq. (7), 40 steps) on the H200; Bragg disk detection (py4DSTEM, workstation CPU) | 0.15 s; 303 s |
| fcc Au (13 radial shells), same GPU pipeline, 2° plan | $2.4 \times 10^5$ patterns/s |
| Joint refinement, same H200 | 78 s |
| **AuAgPd, corrected origin (tolerance 0.030 Å$^{-1}$, two times the radial scatter)** | |
| Predicted reflections within 0.030 Å$^{-1}$ of a measured peak: py4DSTEM (transposed); `scatterem`; py4DSTEM (untransposed); random rotations | 21.8%; 23.5%; 3.2%; 1.2% |
| High-confidence scan positions | 6,142 |
| Any-of-four agreement within 2°: median misorientation | 1.53° |
| Agreement of the single best match | 42.9% |
| Agreement after single-orientation refinement (same $\delta$) | 59.3% |
| Agreement after joint refinement: within 2°; median misorientation | 42.6%; 2.38° |
| Joint refinement: share of measured peaks assigned to crystal components (test of the joint model); same before the origin correction | 24.8%; 11% |
| Measured peaks explained with four orientations per pattern: coarse; Eq. (7); joint refinement | 39.8%; 36.8%; 41.5% |
| Held-out peaks (fit on half of the Friedel groups, scored on the other half): every refinement; random orientations; same test on the simulation, refinements; random | 5.5–5.7%; 4.1%; 33–60%; 0.7–1.8% |
| Agreement at $\delta = 0.03$ Å$^{-1}$; at $\delta = 0.0103$ Å$^{-1}$ (half the smallest shell gap) | 25.9%; 0.8% |
| Agreement after refinement with a $\delta$ different from the coarse match | 33.6% (coarse 59.4%) |
| Explained fraction with one; two orientations per pattern | 15.9%; 26.4% (four: 39.8%) |
| Explained fraction with four orientations per pattern: `scatterem`; py4DSTEM; random rotations | 39.8%; 21.9%; 4.1% |
| Predicted-reflection recall: `scatterem`; random orientations | 23.4%; 1.2% |
| Recall as the excitation-error cutoff widens from 0.005 to 0.08 Å$^{-1}$ | 41.2% to 14.4% |
| Unsupported predictions on a shell with measured peaks (share of all predictions): `scatterem`; random rotations | 44.8%; 37.7% |
| Unsupported predictions on a shell without detected peaks: `scatterem`; random rotations | 31.9%; 61.1% |
| Parameter grid search ($\delta$, $\sigma_s$, $\omega$), explained fraction: best $\delta$ at default $(\sigma_s, \omega)$; joint optimum | 51.5%; 58.6% |
| Explained fraction of the default $\delta = 0.08$ Å$^{-1}$: default $(\sigma_s, \omega)$; $\sigma_s = 0.08$ Å$^{-1}$, $\omega = 0.75$ | 39.8%; 33.2% |
| $WS_2$ explained fraction at its best $\delta$ (0.02 Å$^{-1}$): default $(\sigma_s, \omega)$; AuAgPd-optimal $(\sigma_s, \omega)$ | 42.7%; 41.5% |
| Indexing time (throughput), 8,866 patterns, four matches, NVIDIA H200: matching; plan construction and matching | 0.17 s (51,700/s); 0.26 s (33,900/s) |
| **CuTd** | |
| Gradient refinement (Eq. (7)), 7,273 patterns | 0.3 s |
| Single best match versus py4DSTEM: median misorientation; zone axis within 2° | 2.60°; 50.7% |

| Quantity | Value |
| --- | --- |
| Median internal orientation spread of the five `scatterem` domains | 0.28–1.18° |
| `scatterem` $\Sigma 3$ boundaries: misorientation (deviation from 60°, axis from $\langle 111 \rangle$) | 58.60° (1.40°, 2.6°); 59.70° (0.30°, 0.89°) |
| py4DSTEM $\Sigma 3$ boundaries: deviation from 60° | 0.25–0.57° |
| Joint refinement of two matches: time (NVIDIA H200); explained fraction (unrefined coarse match) | 15 s; 29.0% (30.4%) |
| Joint refinement: agreement with py4DSTEM within 2°; median misorientation | 41.0%; 3.08° |
| Median neighbor-to-neighbor misorientation: joint refinement; Eq. (7) | 1.62°; 0.88° |
| **Au film (SEM)** | |
| Data size on disk: sparse CSR; dense 8-bit array | 8.15 GB; 41.9 GB |
| Explained fraction, four matches: selected; default $(\sigma_s, \omega)$ | 93.9%; 89.8% |
| Patterns with at least four peaks; indexing time including the plan (RTX A6000) | 124,745; 16 s |
| Single-orientation refinement (Eq. (7)) time | 2.3 s |
| Patterns with at least half of their peaks explained: coarse; Eq. (7); joint refinement; random | 65%; 64%; 61%; 0.7% |
| Median explained fraction: Eq. (7); joint refinement; random (mean) | 50%; 50%; 0% (2.4%) |
| Two coarse matches per pattern: median explained fraction; patterns with at least half explained; two random rotations (mean; at least half) | 83%; 97%; 4.9%; 1.7% |
| Joint refinement of two matches (NVIDIA H200) | 63 s |
| Positions within 10° of [001], [101], [111]: coarse map | 3.8%, 6.9%, 6.2% |
| Same: uniformly random orientations | 4.5%, 9.2%, 6.1% |
| Same: after harmonic averaging | 4.2%, 10.8%, 8.0% |
| Same: after Eq. (7); after joint refinement | 3.3%, 6.5%, 6.2%; 4.2%, 7.2%, 6.1% |
| Split-half test positions (lower 200 rows, at least three half-B peaks) | 65,252 |
| NLSTEM on the half scan (sparse events, RTX A6000, with peak detection; median of three runs) | 70 s |
| Mean held-out half-B peaks explained, positions indexed by the raw match: harmonic averaging; raw; NLSTEM; MRF; random | 3.70; 3.48; 3.55; 3.50; 0.17 |
| Patterns with at least half of the half-B peaks explained: raw; harmonic averaging | 57%; 61% |
| Mean held-out peaks explained, all test positions: harmonic averaging; raw | 3.42; 2.77 (tuning rows: same ranking within 2%) |
| NLSTEM neighbors averaged at half dose, median | 23 out of 25 |
| **Joint refinement on the experimental datasets** | |
| $Sb_2Se_3$ scan-to-scan median misorientation, central 3 µm: joint refinement; coarse match | 0.88°; 0.02° |
| Lower bound of $\sigma_q$ (reached on $Sb_2Se_3$) | 0.001 $Å^{-1}$ |
| Share of measured peaks assigned to crystal components: AuAgPd; CuTd; Au film | 24.8%; 22–30%; 80% |
| Fitted log-intensity scale $\sigma_I$ (upper bound 1.0): AuAgPd; CuTd; $Sb_2Se_3$ (two scans); Au film | 0.97; 0.92; 0.76, 0.97; 0.30 |

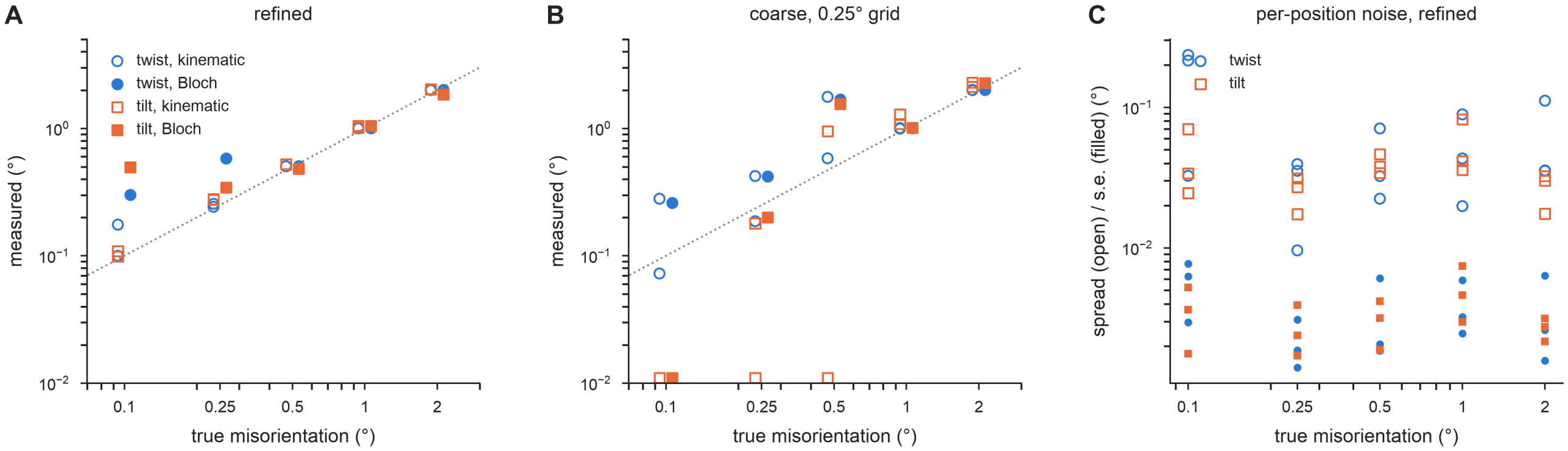

**Fig. S1. Low-angle grain boundaries in simulated Au bicrystals.** **A**, Measured versus true misorientation across a boundary between two halves of a 10 nm Au crystal for twist (rotation about the beam) and tilt (rotation about an in-plane axis) boundaries, using jointly refined orientations (open symbols, kinematic forward model; filled symbols, Bloch-wave model; dotted line, identity). **B**, Same comparison for the coarse match on a 0.25° zone-axis grid; values below 0.01° are drawn at 0.01°. **C**, Median per-position orientation spread within each half (open symbols) and the implied standard error of the boundary angle (filled symbols) after joint refinement. The one base orientation that the matcher does not index is omitted.

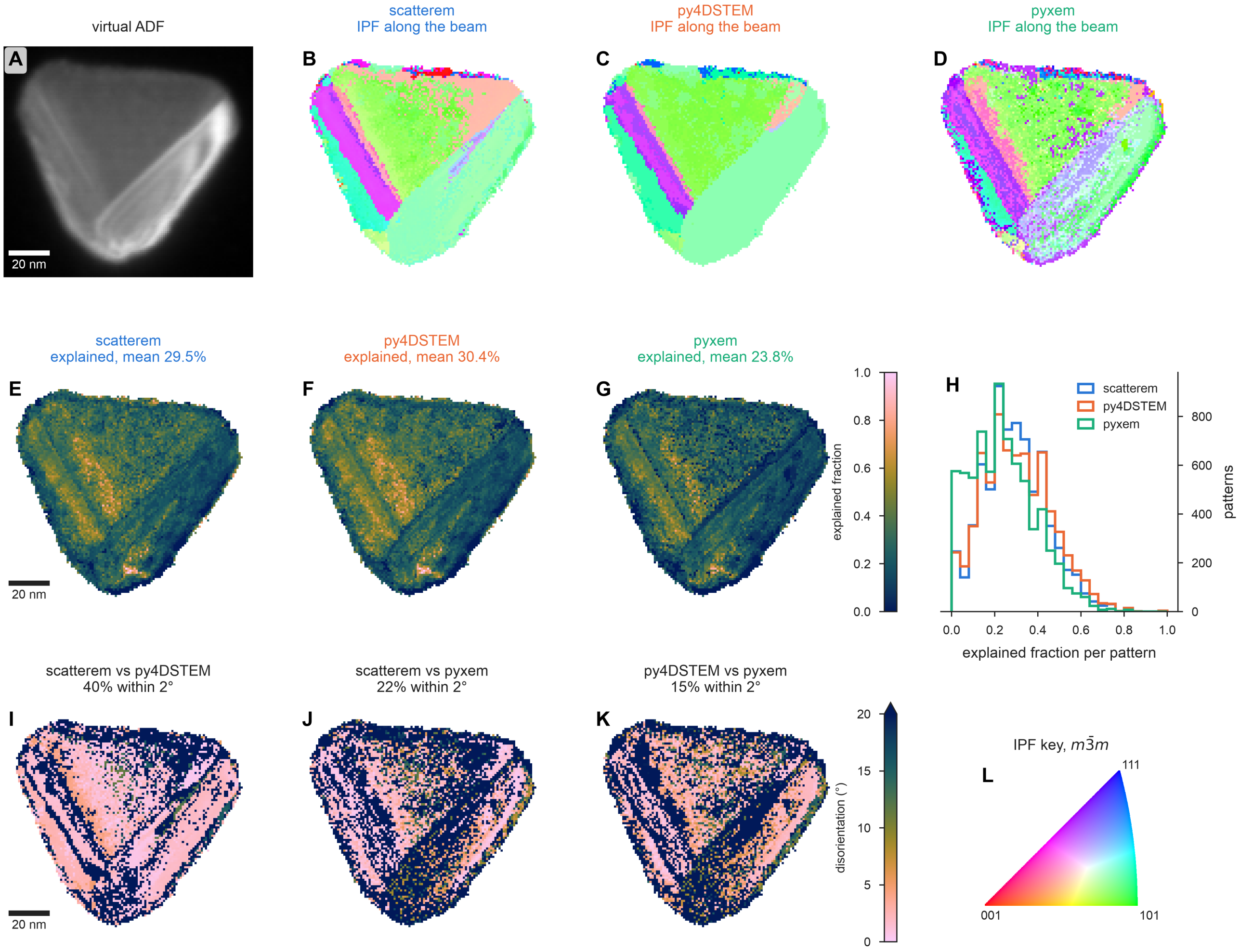

**Fig. S2. Orientation mapping of the untilted CuTd frame with three codes on identical inputs** (7273 patterns, identical centers and reciprocal sampling; `scatterem` and py4DSTEM on the same peak list, pyxem on the dense patterns). **A**, Virtual annular dark field. **B–D**, Inverse pole figure maps along the beam (key in **L**) from `scatterem`, py4DSTEM and pyxem. **E–G**, Per-pattern fraction of measured peaks explained, on one kinematic yardstick applied to every code (Table S6). **H**, Distribution of that fraction. **I–K**, Pairwise symmetry-reduced disorientation between the codes; the share of patterns within $2^\circ$ is given above each map. Scale bars, 20 nm.

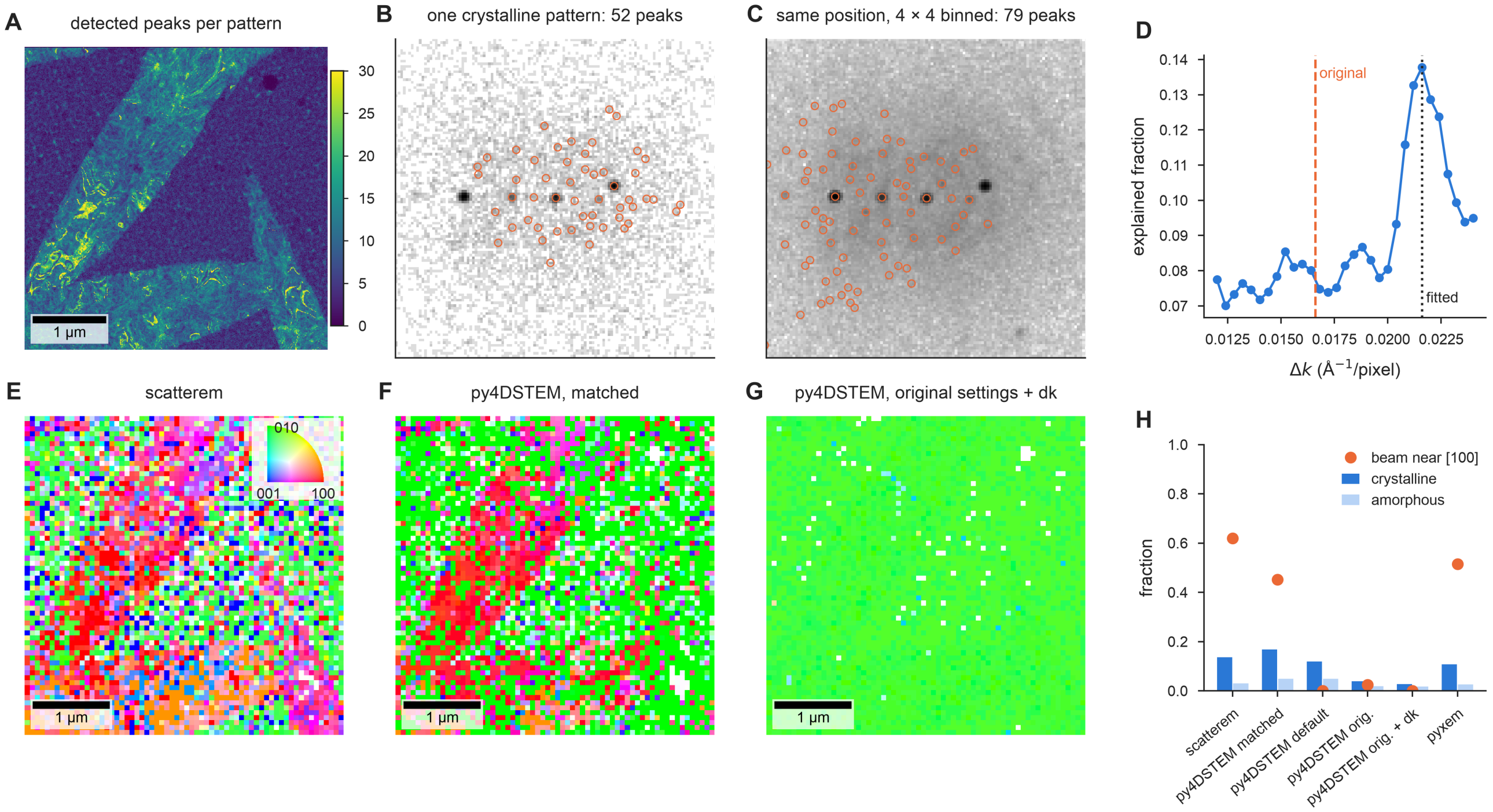

**Fig. S3. An unprecessed in situ frame of crystallizing $Sb_2Se_3$. A**, Number of detected peaks per pattern across the 512 × 512 scan (8.4 nm step), showing crystalline ribbons in an amorphous film. **B**, One crystalline diffraction pattern with its detected peaks, showing a systematic row of Bragg reflections amid amorphous speckle. **C**, Same position after summing 4 × 4 neighboring patterns. **D**, Explained peak fraction on the binned frame versus reciprocal-space pixel size; the dashed line marks the calibration from the earlier analysis and the dotted line marks the fitted value. **E–G**, Inverse pole figure (IPF) maps along the beam on the binned frame (every second position; color key in **E**) from `scatterem` (**E**), py4DSTEM with `scatterem`'s parameters (**F**), and py4DSTEM with the original settings and calibration (**G**). **H**, Fraction of neighbor pairs whose orientations agree within $3^\circ$ on crystalline and amorphous positions (bars), together with the fraction of crystalline positions whose beam direction is closest to [100] (dots).

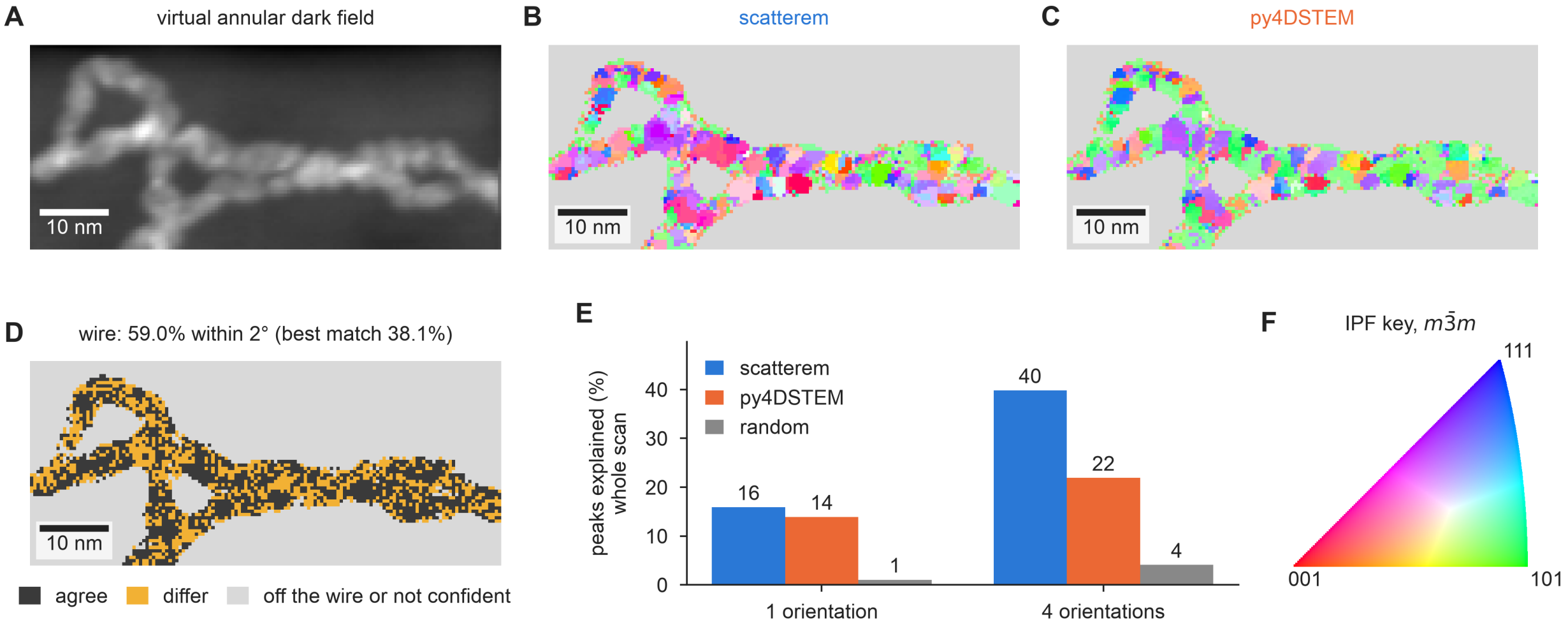

**Fig. S4. Comparison of `scatterem` and py4DSTEM on the AuAgPd nanowire using the same peak list.** **A**, Virtual annular dark-field image. **B**, **C**, Inverse pole figure (IPF) maps along the beam (color key in **F**) for the first coarse match of `scatterem` ($\delta = 0.08$ $Å^{-1}$, **B**) and py4DSTEM (**C**) in the same reference frame; gray marks positions off the wire (Otsu mask of **A**) or outside the high-confidence set. **D**, Positions where any of the top four orientations from one code agrees within 2° with any of the top four from the other; the agreement shares on the wire are printed above the map for any-of-four and single-best matching (59.4% and 42.9% across the full scan). **E**, Mean per-pattern fraction of measured peaks explained by one and by four orientations per pattern across the full scan, compared with uniformly random rotations using the CuTd yardstick (Section S2). Scale bars, 10 nm.

**Table S6.** Orientation mapping of the CuTd frame (7273 patterns). *Explained*: share of measured peaks within 0.0362 $Å^{-1}$ (twice the measured ring scatter) of a reflection with $|s_{\boldsymbol{g}}| < 0.05$ $Å^{-1}$ predicted by the code's orientation; *recall*: share of such predicted reflections with a measured peak nearby. Throughput is the plan build plus the matching stage, without a warm-up run, for `scatterem`, and the matching stage for the other codes; GPU runs share one NVIDIA RTX A6000, CPU runs one Intel i9-10900X. `scatterem`'s 1° grid has 778 zones and py4DSTEM's 1596. [a]With the $\delta$, $\sigma_s$, $\omega$ selected by `scatterem`'s search; [b]with py4DSTEM's own defaults; [c]on the dense patterns.

| Code | Device | Explained | Recall | Patterns/s |
| --- | --- | ---: | ---: | ---: |
| `scatterem` | GPU | 29.5% | 24.9% | 4556 |
| py4DSTEM[a] | CPU | 30.4% | 26.5% | 2.2 |
| py4DSTEM[a] | GPU | 30.4% | 26.5% | 29.8 |
| py4DSTEM[b] | CPU | 31.1% | 26.5% | 16.4 |
| py4DSTEM[b] | GPU | 31.1% | 26.5% | 129.5 |
| pyxem[c] | CPU | 23.8% | 18.7% | 436.4 |
| Random | — | 0.9% | — | — |

**Table S7.** Zone axes of the orientation plan for the eleven Laue groups: number of proper rotations, and number of zone axes in the fundamental domain at a zone step of 2° and 1°. The domain is derived from the operators (main text, Orientation plan); the mirrored branch covers the improper half without more zones.

| Crystal system | Laue group | Proper rotations | Zones, 2° | Zones, 1° |
| --- | --- | ---: | ---: | ---: |
| triclinic | $\overline{1}$ | 1 | 4051 | 16201 |
| monoclinic | $2/m$ | 2 | 2071 | 8191 |
| orthorhombic | $mmm$ | 4 | 1081 | 4186 |
| tetragonal | $4/m$ | 4 | 1036 | 4096 |
| tetragonal | $4/mmm$ | 8 | 552 | 2116 |
| trigonal | $\overline{3}$ | 3 | 1319 | 5287 |
| trigonal | $\overline{3}m$ | 6 | 703 | 2797 |
| hexagonal | $6/m$ | 6 | 707 | 2811 |
| hexagonal | $6/mmm$ | 12 | 382 | 1459 |
| cubic | $m\overline{3}$ | 12 | 389 | 1516 |
| cubic | $m\overline{3}m$ | 24 | 203 | 778 |

**Table S8.** Low-angle grain boundary measurements in simulated 10 nm Au bicrystals (Section S1, Fig. S1). Top: errors and detection rates pooled across the three indexable base orientations (15 twist and 15 tilt boundaries; one kinematic base orientation with median intra-half spread 17° is excluded). A boundary counts as detected when the measured angle exceeds three times the standard error of the mean and lies within 50% of $\theta$. Across all indexable twist and tilt cases (1856 positions per half), the intra-half orientation spread has a median of 0.04° (maximum 0.2°) for joint refinement and 0.02° (maximum 0.2°) for Eq. (7). Bottom: measured boundary angles versus true misorientation $\theta$ for the Bloch-wave base orientation and the median of the two indexable kinematic base orientations. [a]Under joint refinement at $\theta = 0.1°$, one kinematic twist reads 0.18° and misses the 50% detection criterion.

| Boundary and method | Med. abs. err. | Max err. ($\theta \leq 1°$) | Med. rel. err. | Max rel. err. | Detected |
| --- | ---: | ---: | ---: | ---: | ---: |
| Twist, joint refinement (Eq. 9) | 0.005° | 0.33° | 1% | 202% | 80% |
| Twist, single-orientation (Eq. 7) | 0.008° | 0.05° | 1% | 9% | 100% |
| Tilt, joint refinement (Eq. 9) | 0.025° | 0.40° | 5% | 397% | 93% |
| Tilt, single-orientation (Eq. 7) | 0.220° | 0.92° | 90% | 145% | 33% |

| Forward model and boundary | Method | 0.1° | 0.25° | 0.5° | 1° | 2° |
| --- | --- | ---: | ---: | ---: | ---: | ---: |
| Bloch-wave, twist | Coarse | 0.26° | 0.42° | 1.69° | 1.01° | 2.01° |
| Bloch-wave, twist | Eq. (7) | 0.10° | 0.25° | 0.55° | 1.01° | 2.01° |
| Bloch-wave, twist | Joint (Eq. 9) | 0.30° | 0.58° | 0.51° | 1.00° | 2.01° |
| Bloch-wave, tilt | Coarse | 0.01° | 0.20° | 1.55° | 1.01° | 2.27° |
| Bloch-wave, tilt | Eq. (7) | 0.01° | 0.02° | 1.23° | 1.14° | 2.18° |
| Bloch-wave, tilt | Joint (Eq. 9) | 0.50° | 0.34° | 0.48° | 1.05° | 1.84° |
| Kinematic, twist | Coarse | 0.18° | 0.30° | 1.17° | 1.00° | 2.00° |
| Kinematic, twist | Eq. (7) | 0.10° | 0.25° | 0.50° | 1.00° | 2.00° |
| Kinematic, twist | Joint (Eq. 9) | 0.14°[a] | 0.25° | 0.51° | 1.00° | 2.00° |
| Kinematic, tilt | Coarse | 0.00° | 0.09° | 0.48° | 1.18° | 2.21° |
| Kinematic, tilt | Eq. (7) | 0.01° | 0.02° | 0.57° | 0.61° | 1.63° |
| Kinematic, tilt | Joint (Eq. 9) | 0.10° | 0.28° | 0.52° | 1.03° | 2.03° |

**Table S9.** Peak-detection, calibration, and indexing metrics for the experimental unprecessed in situ $Sb_2Se_3$ frame (Section S3, Fig. S3). Top: peak diagnostics before and after 4 × 4 spatial binning and reciprocal-space calibration on the binned frame (noise-control thresholds in Table S3). Bottom: percentage of adjacent scan-position pairs whose orientations agree within $3°$ on crystalline and amorphous regions, and percentage of crystalline positions whose beam direction is closest to $[100]$.

| Diagnostic (experimental in situ frame) | Value |
| --- | ---: |
| Unbinned direct-beam half-maximum radius | 1.3 pixels |
| Unbinned crystalline scan fraction | 20% |
| Unbinned median strong peaks on crystalline patterns (above 60; above 100 counts) | 3; 2 |
| Unbinned crystalline patterns with collinear strong peaks (above 100 counts) | 36% |
| 4 × 4 binned (34 nm step) median detected peaks (crystalline; amorphous) | 36; 12 |
| Binned explained peak fraction: fitted $\Delta k$ (0.0216 $Å^{-1}$/pixel); baseline; earlier $\Delta k =$ 0.0166 $Å^{-1}$/pixel | 13.8%; 8.1%; 8.0% |

| Code and shell setting (4 × 4 binned) | Cryst. agree | Amorph. agree | Near $[100]$ |
| --- | ---: | ---: | ---: |
| `scatterem` (uniform 0.01 $Å^{-1}$ grid) | 14% | 3% | 62% |
| `scatterem` (clustered shells, 0.002 $Å^{-1}$) | 29% | 7% | 76% |
| `scatterem` (uniform grid, $q \leq 1$ $Å^{-1}$) | 29% | — | — |
| py4DSTEM (`scatterem` parameters) | 17% | 5% | 45% |
| py4DSTEM (native defaults) | 12% | 5% | 0% |
| py4DSTEM (original settings, fitted $\Delta k$) | 4% | 2% | 2% |
| py4DSTEM (original settings, $\Delta k = 0.0166$) | 3% | 2% | 0% |
| pyxem (dense patterns) | 11% | 3% | 51% |